\documentclass[twocolumn]{aastex701}

\usepackage{amsmath}
\usepackage{comment}
\usepackage{braket}
\usepackage{bm}
\usepackage{enumitem}
\usepackage{multirow}
\usepackage{makecell}

\usepackage{array}

\begin{document}

\title{Spotlights in the sky: a transdimensional Gaussian-Beam framework for mapping the Gravitational Wave Background with Pulsar Timing Arrays}

\author[0009-0004-7066-5240]{Kushagra N. Nag}
\affiliation{Department of Physics and Astronomy, Texas Tech University, Box 41051, Lubbock, TX 79409, USA}
\email{kunag@ttu.edu}  

\author[0000-0002-8826-1285]{Nihan S. Pol} 
\affiliation{Department of Physics and Astronomy, Texas Tech University, Box 41051, Lubbock, TX 79409, USA}
\email{npol@ttu.edu}

\correspondingauthor{Kushagra N. Nag}

\begin{abstract}

Characterizing anisotropy in the gravitational Wave background (GWB) is crucial for understanding its physical origin. Current pulsar timing array (PTA) anisotropy searches typically employ fixed basis decompositions with a priori truncation, imposing an angular resolution that is not adapted to the information content of the PTA data. We present a data--driven approach to GWB map making using a transdimensional Gaussian beam framework, in which the resolution, strength, location, and number of anisotropic structures are inferred directly from the data. Through injection-recovery studies with both idealized and realistic PTA simulations, we demonstrate that the framework reliably recovers anisotropic signals while allowing the data to determine the appropriate model complexity and angular resolution. We also demonstrate the sensitivity of model selection to the choice of a Signal-to-Noise ratio prior, while showing that the reconstructed angular power distribution remains robust. Our transdimensional Bayesian framework jointly enables parameter estimation and model selection, while null-hypothesis testing provides an independent assessment of detection significance.

\end{abstract}


\section{Introduction}

With increasing evidence for the existence of a nano-Hertz (nHz) GWB \citep{ng15_gwb, EPTA_GWB, PPTA_GWB, MPTA_GWB, CPTA_GWB}, the next major challenge is to identify and characterize its physical origin. In particular, an important question is whether the observed background is predominantly astrophysical, such as from the population of supermassive black hole binaries (SMBHBs) \citep{ng15_cw}, or cosmological, arising from processes in the early Universe such as cosmic inflation, cosmic strings, phase transitions, and scalar-induced GWs \citep{ng15_new_physics}. One method of distinguishing the two is to precisely constrain the spectral characteristics of the GWB, as both types of sources exhibit distinct power spectral densities \citep{anis_cosmo_psd}. The second method involves probing the angular distribution of the GW power in the sky. Astrophysical backgrounds generated by a finite number of nearby loud SMBHBs are expected to exhibit measurable anisotropy \citep{anis_mingarelli}, whereas cosmological backgrounds are generally expected to be significantly more isotropic \citep{cosmo_back}. Hence, detecting and characterizing anisotropy in the GWB plays a key role in distinguishing between astrophysical and cosmological origins. 

There are two frameworks in which PTAs perform anisotropy searches. One is a fully Bayesian framework in which the likelihood is constructed at the time of arrival (TOA) level for all pulsars in the array, leveraging both the auto- and cross-correlations between pulsars (eg. \citet{ng15_anis}). The second is a frequentist framework (like \texttt{MAPS}) in which the likelihood is constructed at the pulsar-pair cross-correlation level \citep{anis_pol}. Despite their different formulations, both approaches aim to characterize the GWB angular power distribution, $\bm{P}(\hat{\Omega})$. Several bases have been developed to model $\bm{P}(\hat{\Omega})$; one involves spherical harmonic expansion, allowing a systematic decomposition of the large-scale anisotropic structure through angular multipoles $L$ (e.g. \citet{anis_thrane}). Extensions based on the square-root spherical harmonic method have also been proposed to ensure positive-definite sky maps while retaining harmonic flexibility (e.g. \citet{anis_taylor_2013}). Alternatively, pixel-based basis discretizes the sky into angular elements, which is well suited for point-like anisotropic structures (eg. \citet{ng15_anis}).

A common limitation of these bases is the need to truncate the basis expansion for computational reasons. This is often done using counting arguments, such as $L_{\text{max}} \sim \sqrt{N_{cc}}$ for spherical harmonics or $N_{\text{pix}} \leq N_{\text{cc}}$ for pixelized maps \citep{romano_cornish_review}, where $N_{cc}$ denotes the number of pulsars. However, these criteria do not reflect the directional anisotropy sensitivity of a PTA \citep{anis_taha, anis_daniel, anis_grunthal}, noise in a PTA, or signals present in a PTA. This leads to constraints in spatial mapping by making assumptions about PTA resolutions. Recent studies have also shown that restricting $L_{\text{max}}$ with the above argument leads to leakage of small-scale angular power and biases in estimates of the angular power spectrum \citep{anis_semenzato, anis_deepali}. \citet{anis_grunthal} proposed a new approach that allows the mapping scheme to exploit the harmonic mode cutoff by applying singular value decomposition regularization to achieve high sensitivity and better source location in pulsar-rich regions. Although it addresses the directional sensitivity of a PTA, this approach still requires manual tuning of the regularized mode threshold.

In this work, we introduce a Bayesian framework for \texttt{MAPS} that includes model selection implementations to identify a data--driven $L_{\rm max}^{\rm best}$. We also develop a data--driven method for GWB map making using transdimensional Bayesian inference with Gaussian beam components on a finely pixelized sky. With a signal-to-noise ratio (S/N) parameterization, this method naturally incorporates noise and signal(s) in the PTA and it's directional sensitivity to anisotropy to determine the angular scale, location, strength, and number of anisotropic structures directly from the data without making any assumptions about the PTA resolution.

The remainder of the paper is organized as follows. In Section \ref{sec:methods}, we briefly review the PTA frequentist framework for anisotropy searches, introduce a Bayesian framework for \texttt{MAPS}, and present our transdimensional Gaussian beam framework. Section \ref{sec:simulations} describes the simulations used to validate our methods. Section ~\ref{sec:results} presents our results, followed by a discussion and future prospects in Section ~\ref{sec:discussion}.

\section{Methods} \label{sec:methods}

\subsection{Frequentist pipeline for anisotropy searches} \label{sec:methods_freq_anis}
Complementary to the PTA Bayesian framework for GWB analysis, the optimal statistic (OS) is a method devised to simultaneously infer the spectral properties of, and inter-pulsar correlations induced by, the GWB \citep{OS_Anholm_2008, ng15_gwb, defiant}. Given $\mathbf{\delta t}_a$ \& $\mathbf{\delta t}_b$ as the vectors of the timing residuals for pulsar a \& b respectively, the timing cross-correlations $\rho_{ab}$, and their uncertainties $\sigma_{ab}$, are given by \citep{OS_Demorest_2013, OS_Chamberlin_2015}, 

\begin{align}
    \rho_{ab} & = \frac{\mathbf{\delta t}_a^T \mathbf{P}^{-1}_a \hat{\mathbf{S}}_{ab} \mathbf{P}^{-1}_b \mathbf{\delta t}_b^T}{\text{tr}[\mathbf{P}^{-1}_a \hat{\mathbf{S}}_{ab} \mathbf{P}^{-1}_b \hat{\mathbf{S}}_{ba}]}, \label{eq:rho} \\
    \sigma_{ab} & = \left( \text{tr}[\mathbf{P}^{-1}_a \hat{\mathbf{S}}_{ab} \mathbf{P}^{-1}_b \hat{\mathbf{S}}_{ba}] \right)^{-1/2} \label{eq:sig}
\end{align}

Here $\mathbf{P}_a = \braket{\mathbf{\delta t}_a \mathbf{\delta t}_a^T}$ is the pulsar auto-covariance matrix. $\hat{\mathbf{S}}_{ab}$ is the cross-covariance matrix scaled by the GWB amplitude and the spatial signature, such that $\mathbf{S}_{ab} = \braket{\mathbf{\delta t}_a \mathbf{\delta t}_b^T} = A^2_{\text{gw}} \Gamma_{ab} \hat{\mathbf{S}}_{ab}$ where $\Gamma_{ab}$ is the overlap reduction function (ORF). These matrices are constructed using information of every pulsar's white noise, intrinsic red noise (IRN), and common red noise parameters from a Bayesian GWB analysis assuming a common uncorrelated red noise (CURN) model for the common component \citep{OS_Anholm_2008, ng15_gwb, defiant}. Assuming an isotropic GWB, the OS also provides estimate of GWB amplitude $A_{\text{gw}}^2$\citep{OS_Chamberlin_2015, defiant}, where the ORF takes the form of Hellings-Downs (HD) correlation pattern that depends only on the angular separation between pulsars \citep{HD}. However, the generalized ORF for an unpolarized GWB is a function of the GWB angular power distribution $P(\hat{\Omega})$ \citep{anis_mingarelli, anis_taylor_2013, gwb_gair, anis_taylor_2020}. In matrix notation \citep{anis_pol},

\begin{equation} \label{eq:matrix_general_orf}
    \bm{\Gamma} = \textbf{RP}
\end{equation}
where \textbf{P} is the GWB angular power distribution vector and \textbf{R} is the overlap response matrix describing the pulsar-pair response to both the $A \in [+, \times]$ GW polarizations.

\texttt{MAPS} is a frequentist anisotropy pipeline that leverages the cross-correlation estimates from the OS and the ORF model from equation \ref{eq:matrix_general_orf} to construct a cross-correlation likelihood in the assumption of stationary Gaussian cross-correlation uncertainties \citep{anis_pol},

\begin{equation} \label{eq:likelihood}
    p(\bm{\rho} | \textbf{P}) = \frac{1}{C} \exp\left( - \frac{1}{2} (\bm{\rho} - \textbf{RP})^T \bm{\Sigma}^{-1} (\bm{\rho} - \textbf{RP}) \right)
\end{equation}
where $C = \sqrt{\det(2 \pi \bm{\Sigma)}}$ is the normalization and $\bm{\Sigma}$ is the pulsar-pair cross-correlation covariance matrix. Note that \texttt{MAPS} defines $\bm{\rho}$ as GWB amplitude scaled cross-correlations and we follow the same definition in our Bayesian implementations. However, in Section \ref{sec:methods_gaussian_beam_basis}, we omit the need for this amplitude scaling by modeling the isotropic and anisotropic components of $\bm{P}$ separately. 

Nevertheless, the traditional OS defined above assumes the PTA being in the weak signal regime, where $\bm{\Sigma}$ is a diagonal matrix of the variance of the cross-correlation estimates, $\bm{\Sigma} = \text{diag}(\bm{\Sigma_0}) = \bm{\sigma_{ab}}^2$. 
However, with GWB becoming dominant in the total red noise contribution of many pulsars in the lowest frequencies\citep{ng15_gwb}, it is important to account for GWB induced covariance in cross-correlations \citep{pair_cov_romano, ng15_gwb_methods}. 
Also, accounting for GWB self noise becomes important in anisotropy searches where the null hypothesis is isotropy \citep{anis_kyle}. 

Recent advancements to traditional OS includes estimation of the dense pulsar-pair covariance matrix, dubbed pair-covariant OS \citep{defiant}. Recent extensions also include measurement of the GWB induced cross-correlations at individual frequencies \citep{defiant}, dubbed per-frequency optimal statistic (PFOS), allowing for narrow-band GWB map making. In addition, with noise-marginalization the OS is computed over many random draws of the parameter posteriors obtained from a CURN GWB analysis, effectively marginalizing over uncertainty in the inferred noise and GWB parameters \citep{NMOS}.

\subsection{Basis representations of GWB power} \label{sec:methods_trad_basis}

\subsubsection{Pixel basis} \label{sec:methods_pixel_basis}
The GWB power can be decomposed into equal-area pixels using the HEALPix pixelization \citet{HEALpix} where the power takes the form:

\begin{equation}
    P(\hat{\Omega}) = \sum_{\hat{\Omega}'} P_{\hat{\Omega}'} \delta^2 (\hat{\Omega}, \hat{\Omega}')
\end{equation}

where $\delta^2 (\hat{\Omega}, \hat{\Omega}')$ is the Kronecker delta function. In HEALPix, $N_{\rm side}$ defines the sky tessellation and $N_{\rm pix} = 12 N_{\rm side}^2$ sets the number of pixels \citep{HEALpix}. The PTA rule of thumb is to set $N_{\rm pix} \leq N_{\rm cc}$ %or $ N_{\rm side} \leq \sqrt{N_{cc}/12}$ 
\citep{romano_cornish_review} given that $N_{\rm side}$ is set to be a power of $2$ \citep{HEALpix}. Here, the search parameters are the power in each pixel. This basis is ideally suited for searching pixel-sized anisotropy. However, the parameter count grows by a factor of $4$ with each successive power of $2$ increase in $N_{\rm side}$, leading to computational challenges.

\subsubsection{Spherical harmonics} \label{sec:methods_LSH_basis}
The GWB power can also be decomposed into spherical harmonics \citep{anis_thrane, anis_taylor_2013, anis_taylor_2020}, which form a set of orthonormal basis functions defined on the sphere. The power in this basis takes the form:
\begin{equation}
    P(\hat{\Omega}) = \sum_{L=0}^{L_{\rm max}} \sum_{M=-L}^{L} c_{LM} Y_{LM}(\hat{\Omega})
\end{equation}
where $\hat{\Omega}$ defines the source location, while multipole $L$ and mode $M$ control the angular scale and azimuthal variation for a given $L$ respectively. The isotropic component is defined by $L=0$ with anisotropy showing up in higher $L$-modes. Here, $Y_{LM}$ denotes the real valued spherical harmonics which is a linear combination of their complex general analogs, and the search parameters $c_{LM}$ are the spherical harmonic coefficients. Here, we set $c_{00}=4\pi$ to ensure that, for an isotropic background we obtain HD correlations \citep{HD}. For a given $L_{\rm max}$, the number of $c_{LM}$ coefficients are given by $(L_{\rm max}+1)^2$.

\subsubsection{Square root spherical harmonics} \label{sec:methods_SSH_basis}
Modeling the power as a linear combination of spherical harmonics allows the power to be negative, which is unphysical. An alternative was proposed that used rejection sampling techniques to ensure the positivity of the sky \citep{anis_taylor_2013, anis_taylor_2015, anis_taylor_2020}. However, an alternative solution that mathematically ensures positive power through modeling the square root of power, rather than the power itself, is represented as \citep{BLIP, anis_taylor_2020} 

\begin{equation}
    P(\hat{\Omega}) = [ P(\hat{\Omega})^{1/2} ]^{2} = \Bigg[ \sum_{l=0}^{l_{\rm max}} \sum_{m=-l}^{l} b_{lm} Y_{lm}(\hat{\Omega}) \Bigg]^2
\end{equation}

where $Y_{lm}$ denotes the spherical harmonics. The coefficients $\{b_{lm}\}$ are the search parameters that are complex for $m \neq 0$. We parameterize $\{b_{lm}\}$ $\forall$ $m\neq0$ by their amplitude $|b_{lm}^{A}|$ and phase $b_{lm}^{\phi}$ \citep{BLIP}. The orthonormality of $Y_{lm}$ allows one to construct a relation between the spherical harmonic coefficients $c_{LM}$ and the $b_{lm}$ coefficients (see equation 30 of \citet{BLIP}). 

In practice, we choose $l_{\rm max} = L_{\rm max}/2$, which is a consequence of Clebsch-Gordon selection rules \citep{BLIP}. The condition for a real GWB power implies that $b_{l,-m} = (-1)^m b_{l,m}^*$ \citep{BLIP}. Given 2 degrees of freedom for the $m\neq0$ coefficients and the dependence of $m<0$ coefficients on $m>0$, the number of search coefficients $\{b_{lm}\}$, given by $(l_{\rm max}+1)^2$, is significantly reduced compared to $\{c_{LM}\}$. 

However, in sqrt. power modeling since the GW energy density spectrum $\mathbf{\Omega}_{\rm gw}(f, \hat{\Omega})$ is proportional to the square of $P(\hat{\Omega})^{1/2}$, we introduce a parity symmetry under transformation $\{b_{l,m}\} \to \{b_{l,-m}\}$ \citep{BLIP}. In addition, there exists scale invariance symmetry under transformation $\{b_{lm}\} \to \{k$ $b_{lm}\}$ due to normalization that ensures $\int_{\hat{\Omega}} P(\hat{\Omega}) d\hat{\Omega} =1$, where $k$ is a constant \citep{BLIP}. This leads to multi-modalities in the $\{b_{lm}\}$ coefficients \citep{BLIP} which we will encounter in Section \ref{sec:results_trad_basis}. In practice, anisotropy searches fix $b_{00}=1$ to break the scale invariance symmetry.

\subsection{Bayesian \texttt{MAPS}} \label{sec:methods_Bayesian_MAPS}
We first present a Bayesian framework for \texttt{MAPS}. A Bayesian framework provides a more natural and intuitive approach to parameter estimation through posterior distributions. It also offers a principled approach towards model selection via Bayes' factors. With the cross-correlation likelihood given by equation \ref{eq:likelihood} and the priors on the parameterized $P(\hat{\Omega})$, $p(\mathbf{P})$, we can use Bayes's theorem to obtain the posterior probability distributions $p(\mathbf{P}|\bm{\rho})$,

\begin{equation}
    p(\mathbf{P}|\bm{\rho}) = \frac{p(\bm{\rho}|\mathbf{P}) p(\mathbf{P})}{\mathcal{Z}}
\end{equation}

where $\mathcal{Z} = \int p(\bm{\rho}|\mathbf{P}) p(\mathbf{P}) d\mathbf{P}$ is the Bayesian evidence or marginalized likelihood. Note that to account for noise-marginalization (described in section \ref{sec:methods_freq_anis}), we define a noise-marginalized likelihood $\mathcal{L}(\bm{\rho}_{\rm NM}|\mathbf{P})$, over the full data vector $\mathcal{\bm{\rho}}_{\rm NM}$ of shape $N$ noise-realizations by $N_{\rm cc}$. It can be approximated by a Monte Carlo integral which is simply the average of the likelihood evaluated at each OS cross-correlation estimate $\mathcal{L}(\mathcal{\bm{\rho}}_{\rm NM}|\mathbf{P}) = N^{-1} \sum_{i=1}^{N} p(\rho_i|\mathbf{P})$. To obtain $p(\mathbf{P}|\rho)$, we make use of several sampling packages outlined below.

\subsubsection{\texttt{PTMCMC} sampler and \texttt{BILBY} package} \label{sec:methods_ptmcmc_bilby}
We use the Parallel Tempering Markov Chain Monte Carlo (\texttt{PTMCMC}) sampler \citep{ptmcmc}, which is widely used in PTA Bayesian analyses (eg. \citet{ng15_gwb})
and is based on the Metropolis--Hastings algorithm \citep{metropolis, hasting} to generate posterior samples. With an initial guess of parameters, at each step, a new set of parameters is proposed from a proposal distribution and accepted with a probability determined by the ratio of the posterior probabilities of the proposed and current states together with the corresponding proposal probabilities. Parallel tempering extends this approach by employing multiple chains at different temperatures ($T$) where the likelihood is  transformed as $p(\rho|\mathbf{P}) \rightarrow p(\rho|\mathbf{P})^{1/T}$. The chains periodically swap states, ensuring proper mixing and exploration of complex posterior distributions.

In addition to \texttt{PTMCMC}, we make our pipeline compatible with the \texttt{BILBY} package \citep{bilby, bilby_doi} that is widely used in LIGO Bayesian analyses. With \texttt{BILBY}, we get access to many MCMC and nested samplers, and in this work we focus on the \texttt{dynesty} nested sampler \citep{dynesty}. Unlike an MCMC sampler, a nested sampler primarily computes Bayesian evidence. It starts with a set of live points sampled from the priors, with each live point forming a contour on the likelihood surface $\mathcal{L}$. During each iteration $i$, the live point with the lowest likelihood is replaced by a new one with the constraint that $\mathcal{L}_{i+1} \geq \mathcal{L}_{i}$. The replaced points referred to as dead points are then used to estimate the shrinkage in the prior volume. Hence, each dead point is assigned an importance weight, using the associated likelihood and the change in the prior volume, through which Bayesian evidence is estimated. The posterior samples are obtained as by-products by resampling the dead points according to their weights.

\subsubsection{Model selection framework} \label{sec:methods_model_select}
We also develop a Bayesian model selection framework with product space sampling (PSS) via the \texttt{PTMCMC} sampler (\citet{prod_space_samp_1995}, \citet{prod_space_samp_2001}, \citet{prod_space_samp_2015},  \citet{anis_taylor_2020}) and \texttt{dynesty} via \texttt{BILBY} package \citep{bilby}. In PSS, we define a hyper-model $\mathcal{H}$ which is simply a super-set consisting of all the models in consideration. The parameters of $\mathcal{H}$ are defined by $\theta_{\mathcal{H}} = \{ \theta_{\cup}, N_{\rm model} \}$ where $\theta_{\cup}$ is the union parameter set based on the parameters of each individual model, and $N_{\rm model}$ is the model index parameter. This hyper-model setup makes the inference in $\mathcal{H}$ space with it's hyper-likelihood a fixed-dimensional problem, where standard sampling techniques can be used to obtain the posterior samples. During each iteration, the sample of $N_{\rm model}$ activates the corresponding indexed model and decides the partition of $\theta_{\cup}$ into active and inactive parameters\footnote{Active parameters are those associated with the active model, while inactive parameters do not depend on the active model}. The hyper-likelihood, which is constructed on $\theta_{\mathcal{H}}$, simply calls the active model's likelihood and allows only $\theta_{N}$ to be passed to it. Provided that the priors of $\theta_{\mathcal{H}}$ are properly normalized, the key result is the Bayes Factor (BF) which is obtained simply by comparing the marginalized posterior distribution of $N_{\rm model}$ across different model indices \citep{anis_taylor_2020}. To ensure proper mixing, where $N_{\rm model}$ frequently explores each model, we add weights to the model that is significantly less favored (similar to the implementation in \citet{anis_taylor_2020}). The BF is then re-weighted which gives a more reliable estimate of the odds ratio. In practice, a simple continuous sampling method is used where $N_{\rm model}$ is converted to an integer in the hyper-likelihood.

On the other hand, with \texttt{dynesty} we naturally obtain Bayesian evidence estimates, as it primarily computes marginalized likelihood. Benefiting from the \texttt{BILBY} compatibility, we obtain BFs by fixing the isotropic model as a noise likelihood with $L_{\rm max}=0$. One can then simply execute separate runs, corresponding to different choices of $L_{\rm max}$, dedicated to finding $L_{\rm max}^{\rm best}$. If the data do not support anisotropic models, then in all runs $L_{\rm max}=0$ will be favored.

\begin{table*}[ht!]
\centering
\renewcommand{\arraystretch}{2.5}

\begin{tabular}{||c|c|c|c|c|c|c|c|c||}
\hline
\multirow{7}{*}{\rotatebox{90}{\textbf{Idealistic Simulations}}} 
& \shortstack[c]{\textbf{Tests} \\ [2pt]} 
& \shortstack[c]{$\mathbf{N_{psrs}}$ \\ [2pt]}
& \shortstack[c]{$\mathbf{\sigma_{ab}}$ \\ [2pt]}
& \shortstack[c]{$\mathbf{A_{iso}}$ \\ [2pt]}
& \shortstack[c]{$\mathbf{\rho_{k}}$ \\ [2pt]}
& \shortstack[c]{$\mathbf{\sigma_{k}}$ \\ [2pt]}
& \shortstack[c]{$\mathbf{\theta_{k}}$ \\ [2pt]}
& \shortstack[c]{$\mathbf{\phi_{k}}$\\ [2pt]} \\
\cline{2-9}

& \shortstack[c]{Iso. + 3GB \\ [1pt]}
& \shortstack[c]{$100$ \\ [1pt]}
& \shortstack[c]{$0.2$ \\ [1pt]}
& \shortstack[c]{$1.0$ \\ [1pt]}
& \shortstack[c]{$\rho_{1} \approx 86$ \\ $\rho_{2} \approx 65$ \\ $\rho_{3} \approx 53$}
& \shortstack[c]{$\sigma_{1} = \pi/8$ \\ $\sigma_{2} = \pi/9$ \\ $\sigma_{3} = \pi/11$}
& \shortstack[c]{$\theta_{1} = 0.33\pi$ \\ $\theta_{2} = 0.7\pi$ \\ $\theta_{3} = 0.45\pi$}
& \shortstack[c]{$\phi_{1} = 1.5\pi$ \\ $\phi_{2} = \pi$ \\ $\phi_{3} = 0.5\pi$ } \\ 
\cline{2-9}

& \shortstack[c]{Detectability I \\ [1pt]}
& \shortstack[c]{$20$ \& $100$  \\ [1pt]}
& \shortstack[c]{[$0.05, 0.1,$ \\ $ 0.5, 1.0$]}
& \shortstack[c]{$1.0$ \\ [1pt]}
& \multirow{2}{*}{
    \shortstack[c]{
        Fix S/N for \\
        varying $\sigma_{\rm k}$, \\
        given PTA
    }
}
& \multirow{2}{*}{
    \shortstack[c]{
        [$1, 5, 10,$ \\ $ 25, 50$] \\ $[\sqrt{d\Omega}]$
    }
}
& \shortstack[c]{$0.45\pi$ \\ [1pt]}
& \shortstack[c]{$1.5\pi$ \\ [1pt]} \\
\cline{3-5} \cline{8-9}%\hline

& \shortstack[c]{Detectability II \\ [1pt]}
& \shortstack[c]{[$20, 40, 60, 80,$ \\ $ 100, 150$]}
& \shortstack[c]{$1.0$ \\ [1pt]}
& \shortstack[c]{$1.0$ \\ [1pt]}
& 
& 
& \shortstack[c]{$0.45\pi$ \\ [1pt]}
& \shortstack[c]{$1.5\pi$ \\ [1pt]} \\
\cline{2-9}

& \shortstack[c]{Resolvability I \\ [1pt]}
& \shortstack[c]{$20$ \& $100$ \\ [1pt]}
& \shortstack[c]{[$0.05, 0.1,$ \\ $ 0.5, 1.0$]}
& \shortstack[c]{$1.0$ \\ [1pt]}
& \multirow{2}{*}{%
    \shortstack[c]{
        Identical \\ beams, \\ given PTA
    }
}
& \multirow{2}{*}{
    \shortstack[c]{
        $20 \sqrt{d\Omega}$
    }
}
& \multicolumn{2}{c||}{
    \multirow{2}{*}{
        \shortstack[c]{
            $\arccos(\mathbf{\hat{n}_{B1}}\cdot\mathbf{\hat{n}_{B2}})=$ \\
            $[0.5,0.75,1.0,$ \\
            $1.25,1.75,2.0]$ \\
            $[\rm FWHM]$
        }
    }
}
\\
\cline{3-5}

& \shortstack[c]{Resolvability II \\ [1pt]}
& \shortstack[c]{[$20, 40, 60, 80,$ \\ $ 100, 150$]}
& \shortstack[c]{$1.0$ \\ [1pt]}
& \shortstack[c]{$1.0$ \\ [1pt]}
& 
& 
& \multicolumn{2}{c||}{} \\
\hline\hline
\multirow{2}{*}{\rotatebox{90}{\shortstack{\textbf{Realistic}\\\textbf{Simulation}}}}

& \shortstack[c]{\textbf{Tests} \\ [2pt]} 
& \shortstack[c]{$\mathbf{\mathcal{M}}$  \\ $\mathbf{[M_{\odot}}]$} 
& \shortstack[c]{$\mathbf{d_L}$  \\ \textbf{{[Mpc]}}}
& \shortstack[c]{$\mathbf{f}$  \\ \textbf{{[nHz]}}}
& \shortstack[c]{$\mathbf{\Phi_0}$  \\ \textbf{{[rad]}}}
& \shortstack[c]{$\mathbf{\psi}$  \\ \textbf{{[rad]}}}
& \shortstack[c]{$\mathbf{\iota}$  \\ \textbf{{[rad]}}}
&  \\
\cline{2-8}

& \shortstack[c]{Injected CW search \\ [1pt]}
& \shortstack[c]{$10^{10}$ \\ [1pt]}
& \shortstack[c]{$30$ \\ [1pt]}
& \shortstack[c]{$\approx 15.81$ \\ [1pt]}
& \shortstack[c]{$\approx 5.33$ \\ [1pt]}
& \shortstack[c]{$\approx 0.81$ \\ [1pt]}
& \shortstack[c]{$\approx 0.47$ \\ [1pt]}
& \\
\hline\hline

\end{tabular}
\caption{Injected values of the Gaussian beam parameters for several injection-recovery tests performed with idealistic simulations. For realistic simulations, the table shows injected values of the CW parameters with $\mathcal{M}$ denoting chirp mass. Both the simulations are discussed in Section ~\ref{sec:simulations}.}
\label{table:all_injections}

\end{table*}

\subsection{Transdimensional framework with Gaussian beam components} \label{sec:methods_gaussian_beam_basis}

\texttt{BILBY} compatibility also allows us to extend the pipeline to use the recently developed \texttt{tBilby} package \citep{tbilby}, which offers access to transdimensional Bayesian inference. 
Using \texttt{tBilby}, we introduce a data-driven approach to PTA mapping using Gaussian beam components. In this approach, we omit the GWB amplitude scaling of the OS cross-correlations and decompose the power into isotropic and anisotropic components given by

\begin{equation} \label{eq:tgb_basis}
    P(\hat{\Omega}) = A_{\rm iso} + \sum_{k=1}^{N_{\rm cw}} A_k B_k(\hat{\Omega})%\frac{A_k}{\sqrt{2\pi \sigma_k^2}} \exp\left({-\frac{\theta^2}{2\sigma_k^2}}\right)
\end{equation}

The isotropic component is modeled as an infinitely wide Gaussian beam and is represented by $A_{\rm iso}$ which denotes the isotropic background amplitude. The anisotropic component is modeled as a superposition of Gaussian beams with $N_{\rm cw}$ being the transdimensional degree (tdegree) parameter that denotes the number of continuous wave (CW) sources. $A_k$ denotes the $k^{th}$-beam amplitude, and $B_k(\hat{\Omega})$ is the Gaussian beam defined as,

\begin{equation} \label{eq:gb_function}
    B_k(\hat{\Omega}) = \frac{1}{\mathcal{Z}_k} \exp\left(-\frac{\Theta^2(\hat{\Omega})}{2 \sigma_k^2}\right)
\end{equation}

Here, $\Theta$ is the response of the beam to all pixels in the sky, defined as the angle between the unit radial vectors of the \texttt{HEALPix} pixels, $\hat{n}_p$ \citep{HEALpix} and the Gaussian beam in spherical coordinates, $\hat{n}_b$, i.e. $\Theta = \arccos(\hat{n}_p \cdot \hat{n}_b)$. This encodes the location of the beam, as $\hat{n}_b = (\sin{\theta_k} \cos{\phi_k}, \sin{\theta_k} \sin{\phi_k}, \cos{\theta_k})$ where $\theta_k$ is the co-latitude and $\phi_k$ is the longitude. In addition, $\sigma_k$ is the beam width (with units of radians) and $\mathcal{Z}_k = \int_{\hat{\Omega}} \exp(-\frac{\Theta^2(\hat{\Omega})}{2 \sigma_k^2}) d\hat{\Omega}$ is the beam normalization factor, with $d\Omega$ being the solid angle (area) of a pixel in \texttt{HEALPix} tessellation.

We use the recently developed \texttt{tBilby} package \citep{tbilby} to setup this transdimensional model. The problem of interest is to infer $N_{\rm cw}$ with the parameters of each beam, including sky location, angular width, and amplitude. Also, as observed in \citet{tbilby}, it is important to employ an order-statistic when working with identical component functions such as the Gaussian beams here, to prevent inference involving label-switching issues. Thus, we define the matched-filter S/N, $\rho_k$ as the noise weighted inner product of the cross-correlations induced by the $k^{\rm th}$-beam.

\begin{equation} \label{eq:tgb_snr}
    \begin{split}
        \rho_k^2 & = <\Gamma^k|\Gamma^k> \\ 
        & = A_k^2 \int_{\Omega} (R \cdot B_k)^T \Sigma^{-1} (R \cdot B_k) d\Omega \\
        & = A_k^2 \mathcal{N}_k
    \end{split}
\end{equation}

With the above relation, we re-parameterize the beam amplitude $A_k$ to the respective $\rho_k$. The above re-parameterization also helps break the $A_k - \sigma_k$ degeneracy, allowing for a better constrain of beam strength. 

Given a discrete uniform prior on the tdegree parameter such that $N_{\rm cw} \in \mathcal{U}(0, N_{\rm cw}^{\rm max})$, the transdimensional inference is represented in a fixed-dimensional parameter space with a maximum number of components $N_{\rm cw}^{\rm max}$. The full parameter vector is then, $\vec{\theta} = \{A_{\rm iso},N_{\rm cw}, \theta_1, \theta_2, ..., \theta_{N_{\rm cw}^{\rm max}}\}$ where $\theta_k = \{\rho_k, \sigma_k, \theta_k, \phi_k\}$ contains the parameters of the $k^{\rm th}$ Gaussian beam. At each step of the sampling process, the dimensionality of the model is controlled by the sampled value of $N_{\rm cw}$, say $N$, as the likelihood is evaluated using $\theta_{k\leq N}$ Gaussian beams in superposition. The parameters corresponding to $\theta_{k>N}$ are referred to as ghost parameters (or ghost Gaussian beams), as they do not contribute to the likelihood. Given the ghost S/N priors properly normalized and the likelihood correctly defined, the marginalized posteriors of non-ghost parameters/beams are simply equal to the case where there are no extra (ghost) beam components. The marginal posteriors of the ghost parameters are thus equal to their priors and are simply removed in post processing \citep{tbilby}.

For transdimensional parameter $\rho$, we adopt a descending order-statistic prior scheme where for a model of degree $N$ (a $N_{\rm cw}$ sample) the ordering ensures $\rho_0 > \rho_1 > ... >\rho_N$ \citep{tbilby}. These ordered priors are constructed by assuming that the unordered S/N prior is defined in the interval ($0, \rm{S/N}_{\rm max}$). From \citet{order_stat}, the prior on the first ordered transdimensional parameter $\rho_0$ follows a beta distribution given by $\pi(\rho_0) \propto \text{Beta}(\rho_0|\alpha=N, \beta=1)$ \citep{tbilby}. Subsequently, following the joint probability density function of any pair of ordered components (detailed in \citet{order_stat, tbilby}) a full set of ordered S/N's can be drawn.

For other transdimensional parameters, we use a log-uniform prior for $\sigma_k$ between $[\sqrt{d\Omega}, \pi/2]$, a sine prior for $\theta_k$ such that $p(\theta_k) = \sin(\theta_k)/2$ for $\theta_{k} \in [0, \pi]$, and a uniform distribution for $\phi_k$ between $0$ and $2\pi$ with periodic boundary conditions. The priors for $\theta_k$ and $\phi_k$ are chosen to impose a uniform prior for the beam sky location by accounting for the spherical coordinate Jacobian in the solid angle element $d\omega=\sin(\theta) d\theta d\phi$. The lower limit on the $\log\sigma_k$ prior is motivated by the fact that a beam smaller than the pixel resolution is physically not possible to resolve, while the upper limit prevents degeneracies with the isotropic component.

With this framework, a single inference thus allows us to jointly address model selection via posterior odds ratio (given by Equation \ref{eq:odds}) and parameter estimation via marginalized posterior distributions of the best model parameters.

\begin{equation} \label{eq:odds}
    \mathcal{O} = \frac{\mathcal{L}(d|N_i)}{\mathcal{L}(d|N_{\rm best})}
\end{equation}
The posterior odds ratio is defined as the ratio of the marginalized likelihood of the model $i$ to that of the fiducial model. The Bayesian \texttt{MAPS} along with the transdimensional anisotropic Gaussian beam framework are available on \texttt{GitHub} as a fork\footnote{https://github.com/kushagrann/MAPS} of \texttt{MAPS}.

\begin{figure}[ht!]
\includegraphics[width=0.45\textwidth]{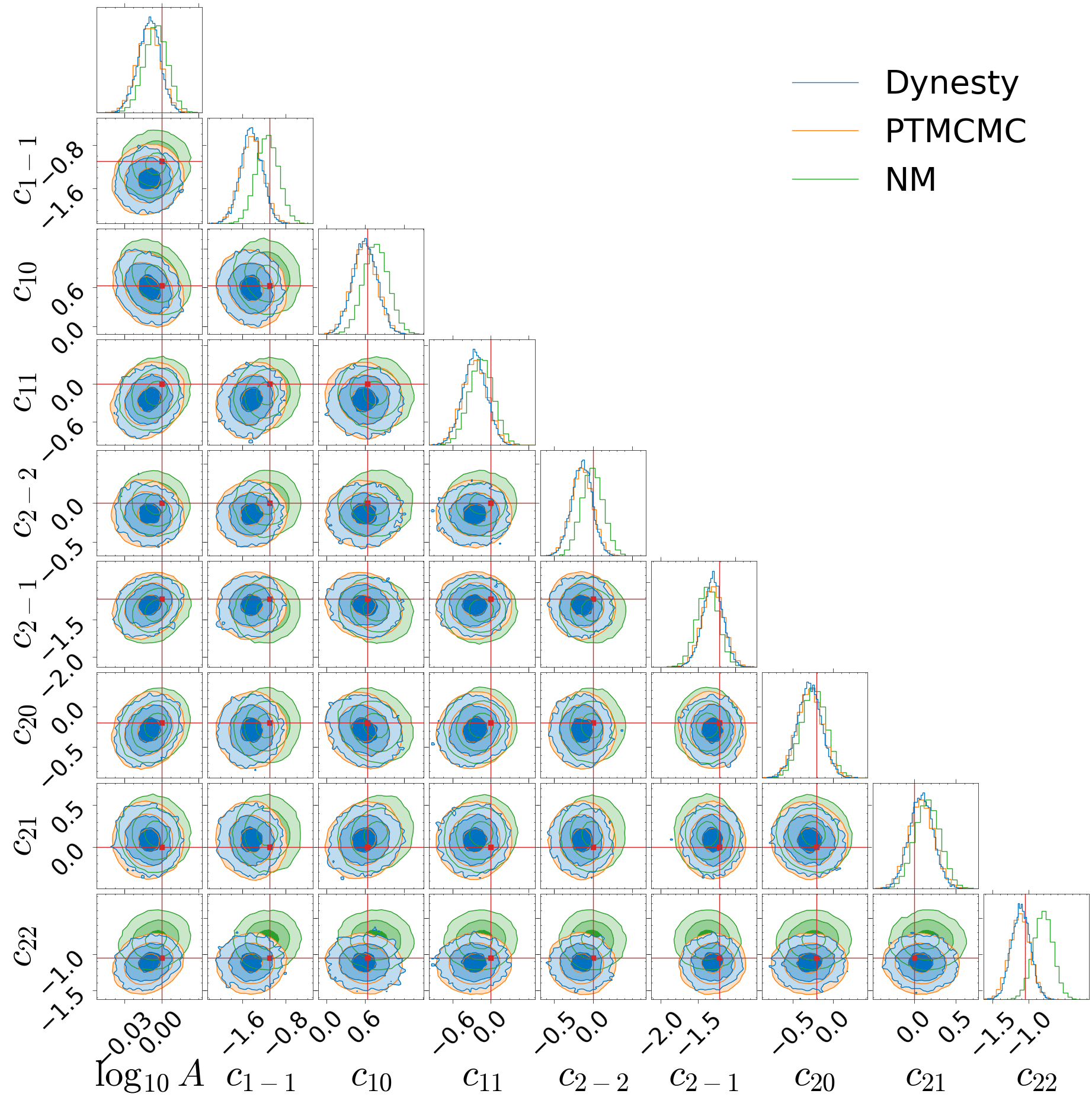}
\caption{The corner plot showing posteriors for $L \leq 2$ $c_{LM}$ coefficients. The blue and orange contours corresponds to posterior distributions obtained with the \texttt{dynesty} and \texttt{PTMCMC} samplers respectively. The green contour shows the same with NM framework (using \texttt{PTMCMC} sampler). The red over-plot lines indicate the true values. The posteriors are in very good agreement, validating the Bayesian implementation.
\label{fig:corner_LSH}}
\end{figure}

\begin{figure}[ht!]
\includegraphics[width=.45\textwidth]{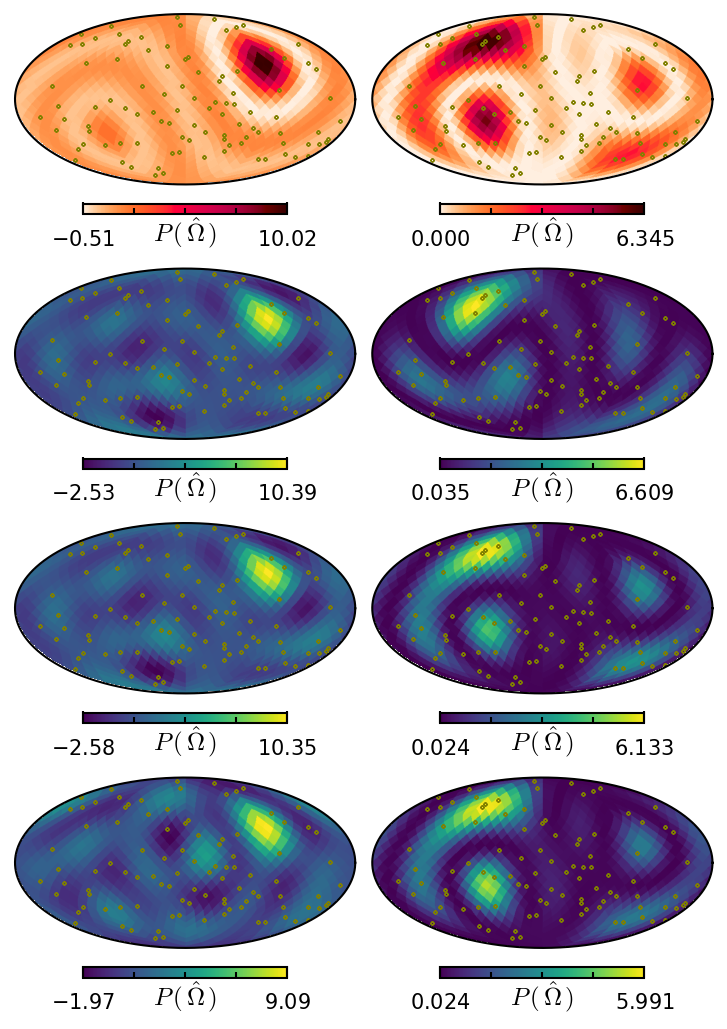}
\caption{The plot shows the injected sky-maps for LSH and SSH simulations in first and second columns of the top row respectively. The recovered sky-maps using \texttt{PTMCMC}, \texttt{dynesty} and NM frameworks are shown in second, third and fourth rows respectively. See Section \ref{sec:results_trad_basis} for a complete discussion.
\label{fig:rec_pow_trad}}
\end{figure}

\begin{figure*}[ht!]
\includegraphics[width=\textwidth]{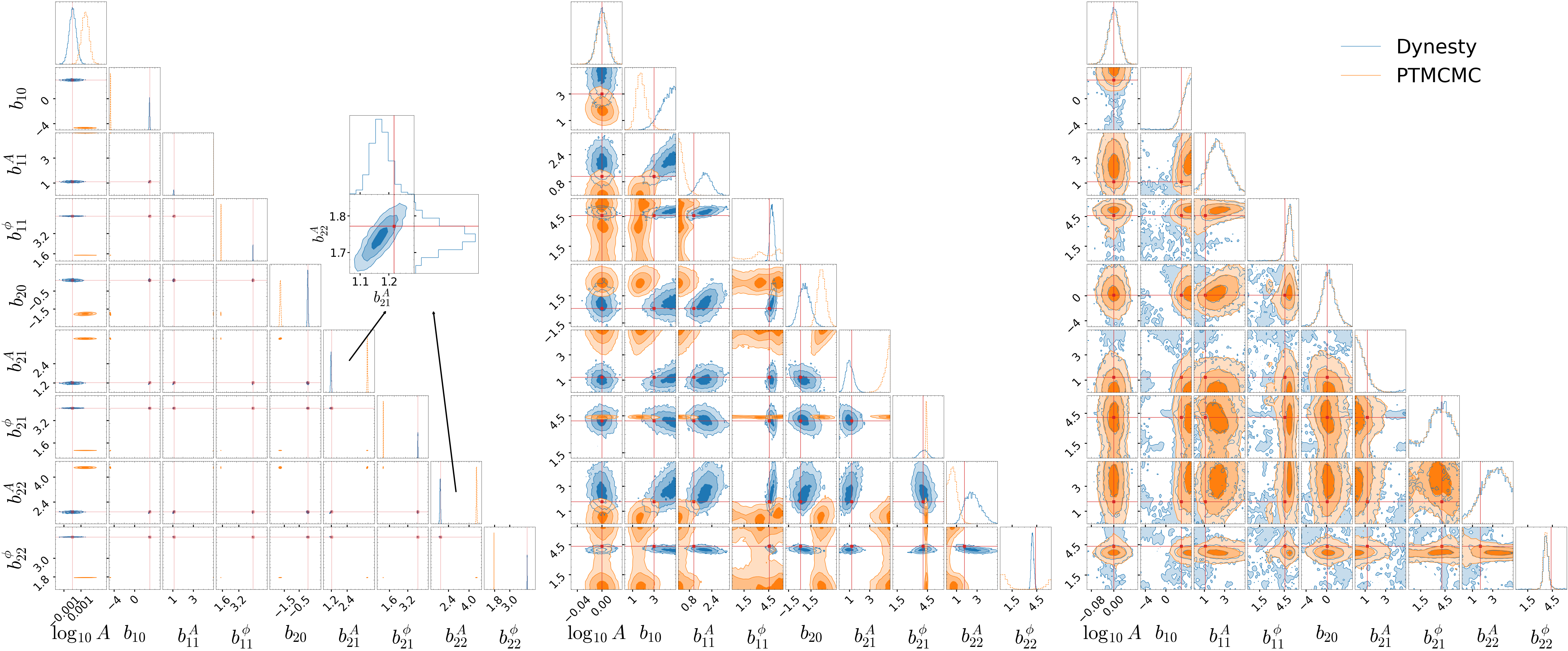}
\caption{Corner plot showing the posterior distributions of $b_{lm}$ coefficients obtained from \texttt{dynesty} (blue contours) and \texttt{PTMCMC} (orange contours) samplers. The left, middle and right panels corresponds to the cases where we simulated the cross-correlations by assuming $\sigma_{ab}=0.01, 0.2,$ and $0.5$ respectively. The red over-plot lines indicate the true values. Going from left to right panel, \texttt{PTMCMC} transitions from inaccurate to accurate recovery with posteriors agreeing with \texttt{dynesty}.
\label{fig:corner_SSH}}
\end{figure*}

\section{Simulations} \label{sec:simulations}

To validate our Bayesian framework, we perform several injection-recovery tests. We classify our simulations into two categories; idealistic simulations done at the cross-correlation level, and realistic simulations done at the TOA level. With idealistic simulations, we focus on all bases individually by assuming $100$ pulsars uniformly distributed across the sky and choosing a set of ``injected'' values for $\{c_{lm}\}$, $\{b_{lm}\}$ and Gaussian beam parameters, and calculate the theoretical cross-correlations given by eq. \ref{eq:matrix_general_orf}. For linear and square root spherical harmonics we use $L_{\rm max} = 6$ for our injections, and run our pipeline with the same basis expansion cut-off. We assume a diagonal cross-correlation covariance matrix with value $\sigma_{ab}=0.2$ (as a reference, the maximum value of HD correlations is $0.5$). For all our tests, we add Gaussian noise by drawing a random sample from a gaussian with mean $\bm{\mu}=\bm{\Gamma_{ab}}^{\textbf{simulated}}$ and standard deviation $\bm{\sigma}_{\textbf{noise}}=\bm{\sigma_{ab}}$. For noise marginalization, we draw $10^3$ random samples and treat them as $10^3$ noise draws of our simulated cross-correlations. Table \ref{table:all_injections} shows the injected parameters for all the tests we performed using our Gaussian beam method with $N_{\rm side}=64$. Apart from the injection-recovery tests, we investigate the performance of Gaussian beam parameterization by a series of controlled injection studies. These tests are designed to quantify $(a)$ the detectability of an anisotropic structure, and $(b)$ the angular resolution with which $2$ localized structures can be recovered, as a function of signal significance and PTA size.

Furthermore, to test the performance and reliability of the transdimensional Gaussian beam method, we create a more realistic PTA simulation using $67$ pulsars in the NANOGrav $15$ year dataset (NG15 \citet{ng15_dataset}). We use the same timing models and pulsar sky locations as the real dataset, and generate epoch-averaged TOAs of each pulsar \citep{astro_milestone_pol} which reduces the number of TOAs and improves the computational efficiency of analyzing the dataset. Next, we inject IRN, with values measured from the real dataset \citep{ng15_dataset}, to all the simulated pulsars. We then inject an isotropic GWB with $A_{\text{gw}}= 2.4 \times 10^{-14}$ and $\gamma = 13/3$ at a reference frequency of $1/$yr, consistent with the findings of the NG15 GWB analysis \citep{ng15_gwb}. Finally, we inject a single CW source in the $8^{\rm th}$ frequency-bin with the parameter values shown in Table \ref{table:all_injections}. To obtain pulsar-pair cross-correlations, we first performed a CURN analysis using \texttt{ENTERPRISE} \citep{enterprise}, and \texttt{enterprise}\_\texttt{extensions}\citep{enterprise_extensions} packages, and \texttt{PTMCMC} sampler \citep{ptmcmc}. The white noise model for all pulsars was fixed to EFAC $=1$. The IRN of all pulsars was modeled using $30$ frequencies. The GWB was modeled as a CURN power-law with the first $14$ frequencies, similar to the findings in \citep{ng15_gwb}. Finally, with the posteriors of every pulsar's IRN parameters and the common uncorrelated GWB spectral parameters, we used the \texttt{Defiant} package \citep{defiant} to compute the pair-covariant and non-pair-covariant versions of PFOS. Leveraging the cross-correlation data from PFOS variants, we deploy our transdimensional Gaussian beam framework to conduct targeted anisotropy searches at the injected frequency bin.

\section{Results} \label{sec:results}

\subsection{Idealistic simulations with ``traditional'' bases} \label{sec:results_trad_basis}
We first test our Bayesian implementation on the traditional anisotropy bases. For linear spherical harmonics (LSH), we adopted a uniform prior on the
$\{c_{LM}\}$ coefficients in the interval $[-5, 5]$ and a log-uniform prior on the amplitude correction parameter such that $\log_{10}A \in [-2, 2]$. Figure \ref{fig:corner_LSH} shows the corner plot of resulting posterior distributions where we find an accurate recovery of the $\{c_{LM}\}$ coefficients, with both \texttt{dynesty} and \texttt{PTMCMC} samplers. The first column of Figure \ref{fig:rec_pow_trad} shows the simulated and recovered sky-maps, which further validates our Bayesian framework.

For square root spherical harmonics (SSH), the priors are uniformly distributed for $b_{l0}$, $b_{lm}^{A}$, and $b_{lm}^{\phi}$ over the range $[-5, 5]$, $[0, 5]$, and $[0, 2\pi]$, respectively. The Middle panel of Figure \ref{fig:corner_SSH} shows the resulting posterior corner plot. Interestingly, we do not recover the true values with the \texttt{PTMCMC} sampler whereas \texttt{dynesty} is able to recover them accurately. To explore further, we considered $\sigma_{ab}=0.01$ and $\sigma_{ab}=0.5$ in our idealistic simulations, which we refer to in this section as strong and weak signal regimes respectively. As shown in Figure \ref{fig:corner_SSH}, we find that \texttt{dynesty} was able to recover the true values in all cases, whereas \texttt{PTMCMC} was unable to recover them in the strong and intermediate (where $\sigma_{ab}=0.2$) signal regimes. This is because of the degeneracy in the SSH (see Section \ref{sec:methods_SSH_basis} and more in \citet{BLIP}) and the capability of a nested sampler like \texttt{dynesty}, to find global maxima by a comprehensive exploration of the likelihood space using a set of live points. Finally, the second column of Figure \ref{fig:rec_pow_trad}, showing the simulated and recovered sky-maps, reveals the presence of multiple modes in SSH as we recover similar hot-spots for all the cases irrespective of an accurate recovery of $\{b_{lm}\}$ with \texttt{PTMCMC}. This suggests the presence of degeneracies in the conversion of $\{b_{lm}\}$ to $\{c_{LM}\}$ coefficients when computing the resulting angular distribution, associated with the parity and scale invariance symmetries of the $\{b_{lm}\}$ coefficients.

\begin{figure}[ht!]
\includegraphics[width=0.45\textwidth]{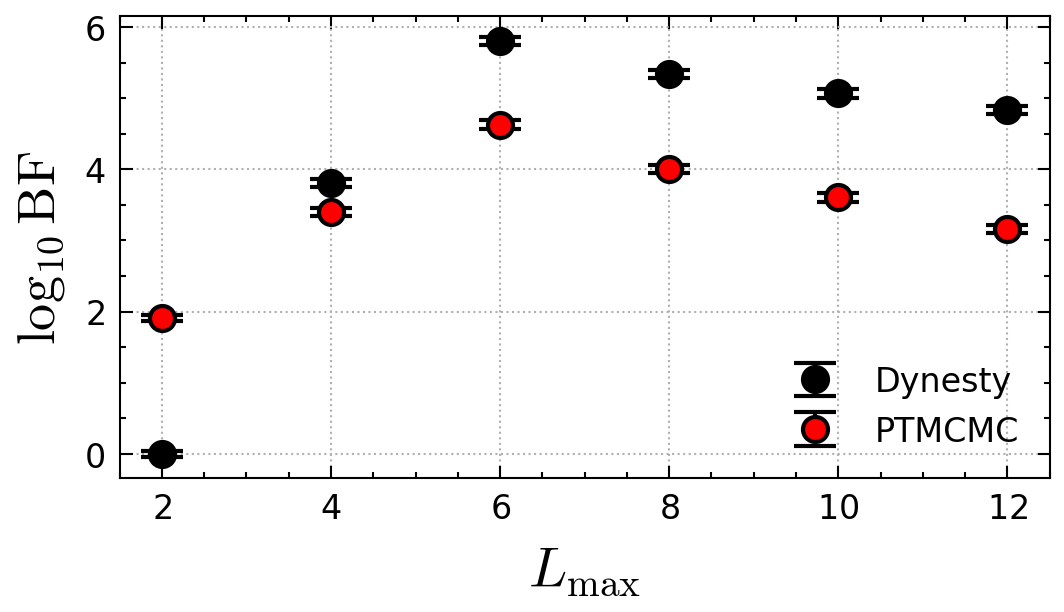}
\caption{The plot represents $\log_{10}$ BF as a function of $L_{\rm max}$, correctly favoring the injected $L_{\rm max}=6$ model. See Section \ref{sec:results_trad_basis}.
\label{fig:model_selection_ssh}}
\end{figure}

Next, we test our model selection framework. We simulated our cross-correlations using SSH with $L_{\rm max}=6$ and assumed $\sigma_{ab}=0.5$. For PSS with \texttt{PTMCMC}, we constructed the hypermodel $\mathcal{H}$ with $7$ models, each with a unique choice of $L_{\text{max}} \in \{0, 2, 4, 6, 8, 10, 12\}$. With \texttt{dynesty}, we executed multiple runs with each corresponding to a particular choice of $L_{\rm max}$ specified above (except for $L_{\rm max}=0$). Note that since $l_{\rm max}=L_{\rm max}/2$, we only choose even values of $L_{\rm max}$. Figure \ref{fig:model_selection_ssh} shows the resulting BF, where we find that both methods recovered the injected $L_{\rm max}=6$, validating our model selection implementations, and demonstrating a data--driven approach towards choosing $L_{\rm max}^{\rm best}$ with which we would further perform anisotropy searches. Note that the reference model for \texttt{PTMCMC} and \texttt{dynesty} is an isotropic model where $L_{\rm max}=0$, with and without the ORF amplitude correction parameter ($\log_{10}A$) respectively. The recovered sky-map and posterior distributions for $L_{\rm max}^{\rm best}=6$ are the same as shown in Figures \ref{fig:rec_pow_trad} (right column) and \ref{fig:corner_SSH} respectively.

Note that for NM demonstrations, we work with the LSH basis and show posterior distributions in Figure \ref{fig:corner_LSH}. However, this implementation is independent of the anisotropy basis and sampling method and also works with our model selection framework.

\begin{figure}[ht!]
\includegraphics[width=0.45\textwidth]{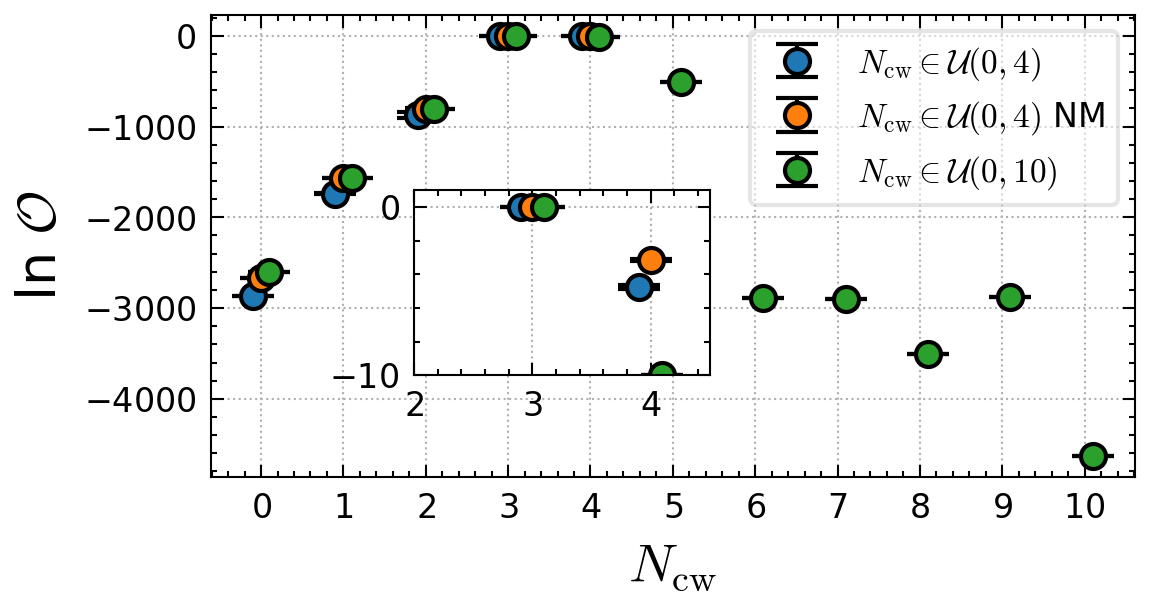}
\caption{The plot shows odds ratio as a function of $N_{\rm cw}$ from Iso.$+ 3$ GB test, validating the model selection aspect of our transdimensional framework. The inset plot is a zoomed version for better readability near the true $N_{\rm cw}$. The legend denotes the different choices of $N_{\rm cw}$ prior used in the test, where NM corresponds to the run including noise-marginalization.
\label{fig:odds_3beams}
}
\end{figure}

\begin{figure}[ht!]
\includegraphics[width=0.45\textwidth]{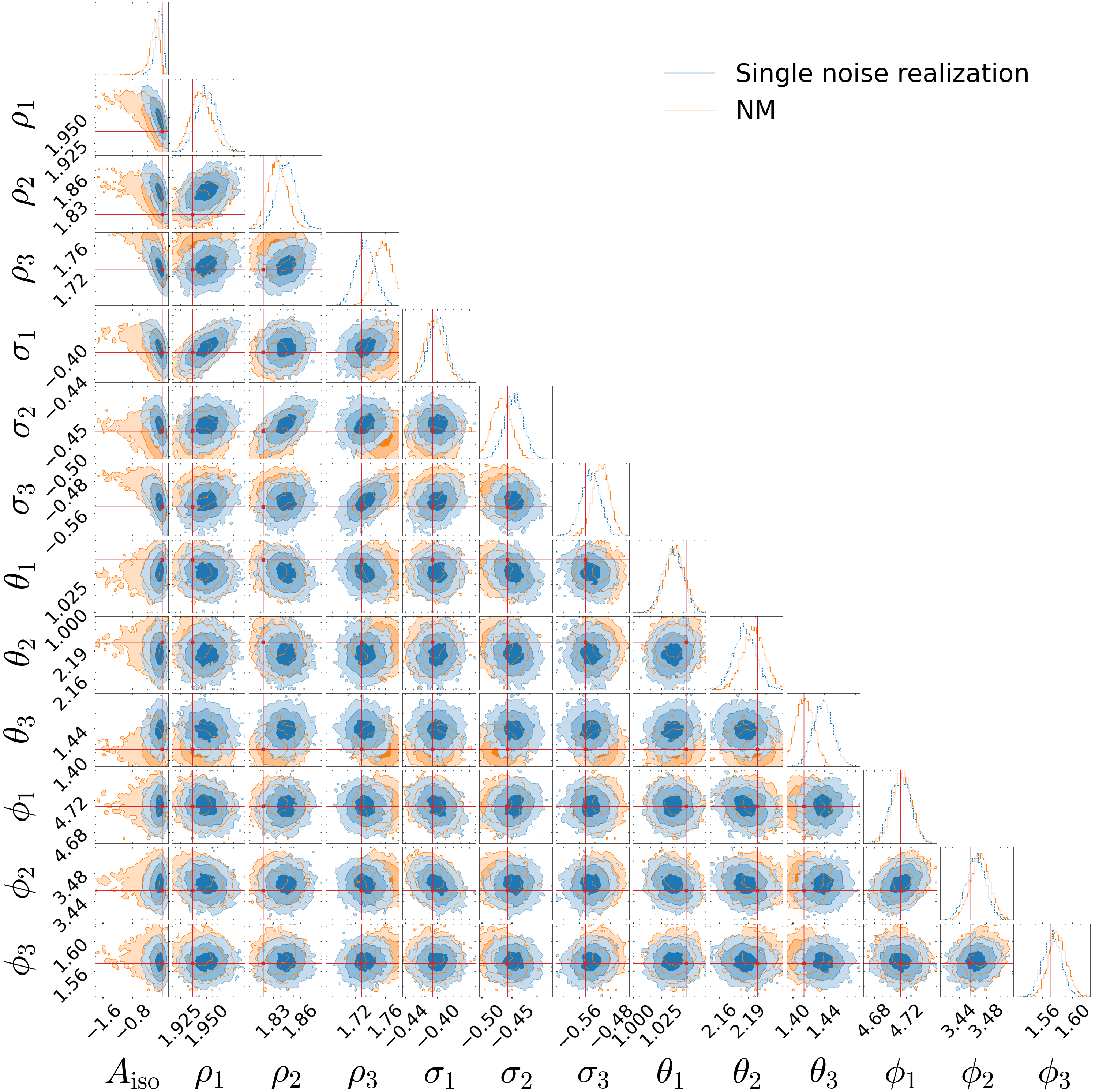}
\caption{Corner plot showing the posterior distribution of $N_{\rm cw}^{\rm best}$ Gaussian beam parameters, from Iso. $+$ $3$ GB test, validating the parameter estimation aspect of our transdimensional framework. The blue and orange contours correspond to a single noise realization and NM runs respectively, with the red over-plot lines indicating the true values. Note that $A_{\rm iso}$, $\rho_k$'s, and $\sigma_k$'s are in their $\log_{10}$-form, as discussed in Section \ref{sec:results_beam_ideal}.
\label{fig:corner_3beams}
}
\end{figure}

\begin{figure}[ht!]
\includegraphics[width=0.45\textwidth, height=0.25\textwidth]{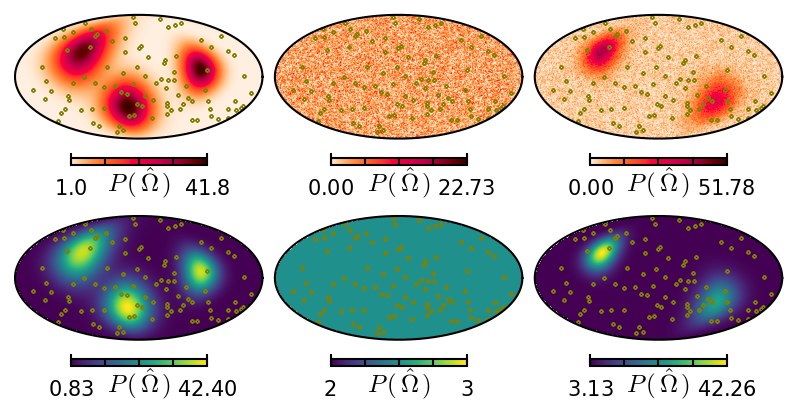}
\caption{The simulated (top row) and posterior averaged reconstructed sky-maps (bottom row) from our transdimensional anisotropic Gaussian beam framework. Columns $1$, $2$, and $3$ correspond to our simulations with Iso. $+ \; 3$ GB, Stat. Iso. and Stat. Iso. $+ \; 2$ GB respectively. %The recovered sky-maps are accurate estimates of the injected.
\label{fig:rec_pow_beams}}
\end{figure}

\begin{figure*}[ht!]
\includegraphics[width=\textwidth]{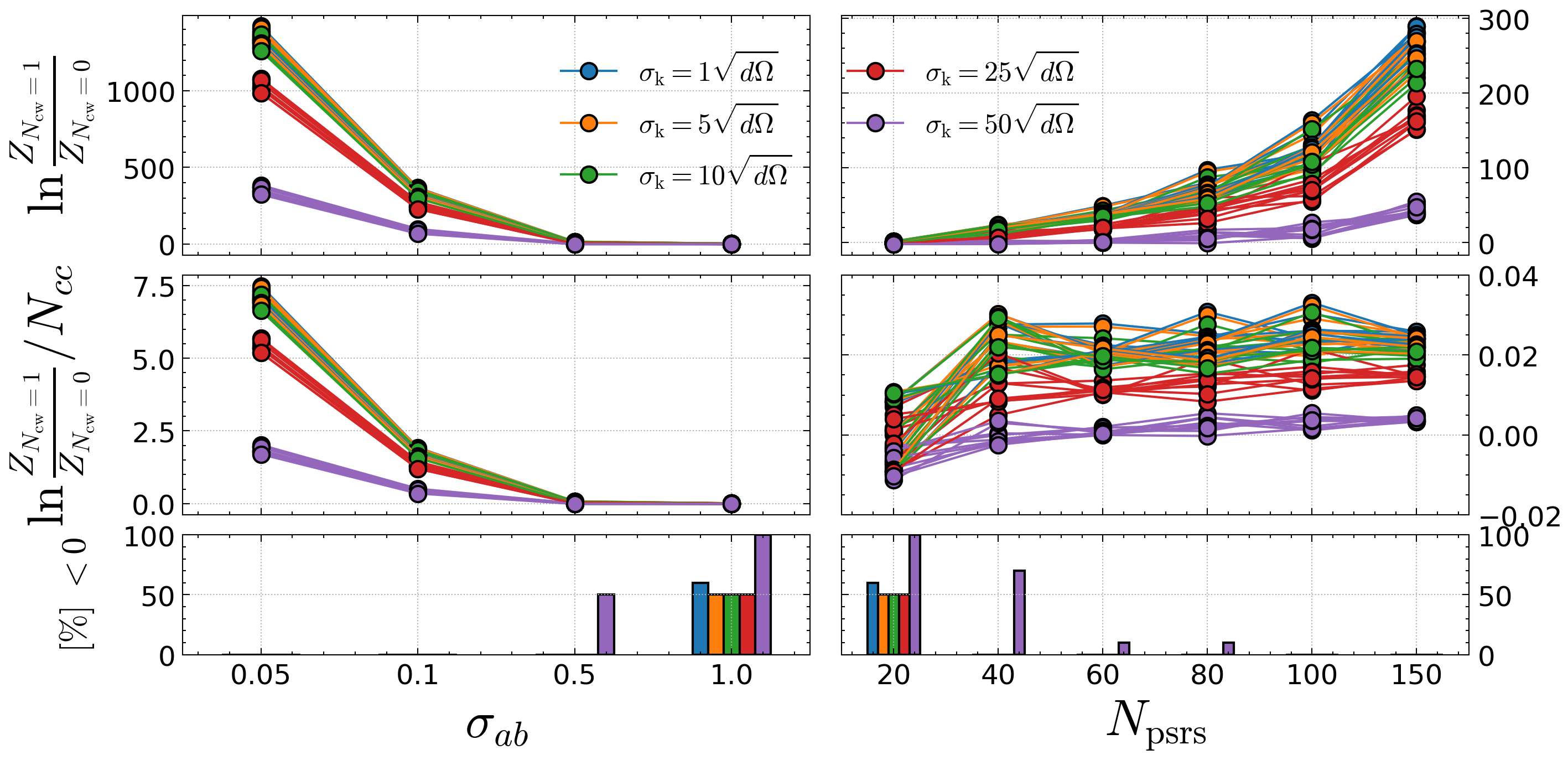}
\caption{The plot shows how the evidence for $N_{\rm cw}=1$ model over $N_{\rm cw}=0$ scales with $\sigma_{ab}$ (left column) and $N_{\rm psrs}$ (right column) for different choices of beam spread $\sigma_k$. Top and middle rows plot the absolute and normalized (by $N_{cc}$) odds ratio, while the third row shows the fraction of runs that favored the isotropic model. For each condition in the legend, individual scatter points represent $10$ distinct noise realizations. See Section \ref{sec:results_detect_resolve} for a complete discussion.
\label{fig:evidence_detectability}}
\end{figure*}

\subsection{Idealistic simulations with transdimensional Gaussian beam components} \label{sec:results_beam_ideal}
Now, we focus on our transdimensional Gaussian beam framework. The prior on $\log_{10}A_{\text{iso}}$ is uniformly distributed over the interval $[-2,2]$. We assign $N_{\rm cw}$ a discrete uniform prior over $[0, 4]$. The priors on unordered transdimensional S/N parameters are log-uniform distributed such that $\log_{10}\rho_k \in [0, 4]$ with descending ordering enforced as described in section \ref{sec:methods_gaussian_beam_basis}. Finally, the priors on other transdimensional beam parameters, namely $\sigma_{\rm k}, \theta_k, \phi_k$ are kept the same as mentioned in Section \ref{sec:methods_gaussian_beam_basis}.

For the isotropic background $+ \; 3$ Gaussian beams injection, Figures \ref{fig:odds_3beams} and \ref{fig:corner_3beams} show model selection and parameter estimation results respectively. With the former, we find that the posterior odds ratio correctly supports $N_{\rm cw}^{\rm best}=3$ in all cases irrespective of $N_{\rm cw}$ prior choices, while the latter shows an accurate recovery of the injected values. Note that in NM, the S/N defined by the equation \ref{eq:tgb_snr} is a distribution evaluated at each OS noise draw, and we compute the mean in each iteration that allowed for a one-to-one correspondence between $A_k$ and $\rho_k$. We further tested our model against a statistically isotropic background (Stat. Iso.) simulated using a Gaussian $\mathbf{P}$ centered at $\mu =2$ with $\sigma=5$, and Stat. Iso. $+ \; 2$ Gaussian beams. Note that we clip negative values of $\mathbf{P}$ at $0$ to enforce physical non-negativity. values of $\mathbf{P}<0$ The odds ratio correctly favored $N_{\rm cw}^{\rm best} = 0$ and $N_{\rm cw}^{\rm best} = 2$ in the above two cases respectively, ensuring that these statistical hot-spots do not impose a misidentification of anisotropic structures. The simulated and recovered skymaps for all these cases are shown in figure \ref{fig:rec_pow_beams}.

\section{Detection and Resolution of Gaussian beams in idealistic simulations} \label{sec:results_detect_resolve}
We now investigate how the statistical evidence (a) for an anisotropic Gaussian beam and (b) for the angular resolving power of $2$ beams scales with the sensitivity ($\sigma_{ab}$) and size ($N_{\rm psrs}$) of the PTA. As outlined in Table \ref{table:all_injections}, our simulations for (a) consist of a single Gaussian beam with $5$ unique choices of $\sigma_k$ (in terms of pixel resolution $\sqrt{d\Omega}$), where we fix the S/N by adjusting their amplitudes. For (b), we consider two identical Gaussian beams with $6$ unique choices of their angular separation $\Phi_{12} = \arccos\left(\mathbf{\hat{n}_{B1}} \cdot \mathbf{\hat{n}_{B2}}\right)$. This is done by fixing $B1$'s location and setting $B2$'s location such that $\Phi_{12}$ corresponds to the desired angular separation in terms of their full width at half maximum (FWHM). We consider $10$ noise realizations for each simulated configuration. As summarized in Table \ref{table:all_injections}, for the simulations in (a), Detectability I and II comprise $400$ and $300$ simulations respectively, exploring variations in $\sigma_{ab}$ and $N_{\rm psrs}$ respectively, with $5$ unique choices of $\sigma_k$ for each case. Similarly, for the simulations in (b), Resolvability I and II comprise $480$ and $360$ simulations respectively, exploring variations in $\sigma_{ab}$ and $N_{\rm psrs}$ respectively, with $6$ unique choices of $\Phi_{12}$ for each case.

\begin{figure*}[ht!]
\includegraphics[width=\textwidth]{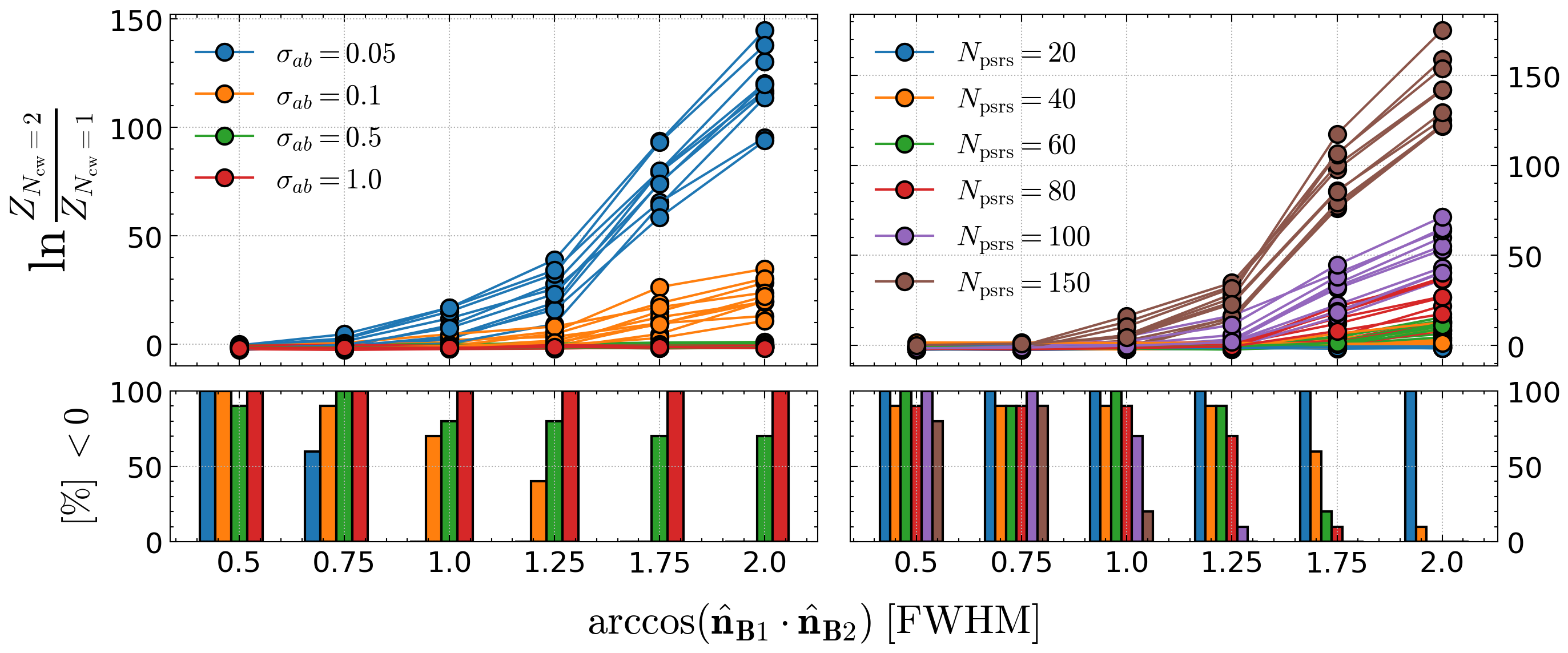}
\caption{The plot shows how the evidence for $N_{\rm cw}=2$ model over $N_{\rm cw}=1$ scales with two beams angular separation, $\sigma_{ab}$ (left column) and $N_{\rm psrs}$ (right column). Top row plots the absolute odds ratio while the bottom row shows the fraction of runs that favored $N_{\rm cw}^{\rm best}=1$. For each condition in the legend, individual scatter points represent $10$ distinct noise realizations. See Section \ref{sec:results_detect_resolve} for a complete discussion.
\label{fig:evidence_resolvability}}
\end{figure*}

For single Gaussian beam tests, Figure \ref{fig:evidence_detectability} shows the scaling of the odds ratio, calculated by comparing the $N_{\rm cw}=1$ and $N_{\rm cw}=0$ model evidences, as a function of $\sigma_{ab}$ (left column with $N_{\rm psrs}=20$) and $N_{\rm psrs}$ (right column with $\sigma_{ab}=1.0$). From the top row, as expected, we find that the odds ratio increases with decreasing $\sigma_{ab}$ and increasing $N_{\rm psrs}$, indicating improved detectability of a localized anisotropic feature. In addition, with fixed S/N, the odds ratio for a beam with $\sigma_{k}=\sqrt{d\Omega}$ is higher than that for $\sigma_{k}=50\sqrt{d\Omega}$. This is because in the limit $\sigma_{k}\to \infty$, the degeneracy between the anisotropic Gaussian beam and the isotropic component (a beam with infinite spread) increases, making broad beams more statistically difficult to distinguish than narrower ones. This also highlights that this particular framework consisting of Gaussian beams is better suited to detecting sharp and narrow features, such as point sources, rather than structures with large angular spread on the sky.
 
Furthermore, normalizing the odds ratio by $N_{cc}$ in the second row of Figure \ref{fig:evidence_detectability}, we find that with our assumption of identical pulsars (having the same $\sigma_{ab}$ for all pairs), the quadratic scaling with $N_{\rm psrs}$ and the increase in the total evidence beyond $40$ pulsars reflects the larger number of available cross-correlations, rather than an increase in the information content of each individual measurement. Lastly, the third row plots the fraction of runs (out of $10$ noise realizations) for each case that resulted in a negative log odds ratio (where $N_{\rm cw}=0$ is favored). For $N_{\rm psrs} = 20$ with $\sigma_{ab}=1.0$, $50\%$ or more of the runs favored $N_{\rm cw}^{\rm best}=0$ across all choices of $\sigma_{\rm k}$ while the broadest beam ($50\sqrt{d\Omega}$) is classified as isotropic in every realization. For $N_{\rm psrs} \geq 60$, except for a single realization of the broadest beam ($50\sqrt{d\Omega}$), all realizations of all beam widths correctly favored $N_{\rm cw}^{\rm best}=1$.

Finally, for two Gaussian beam resolution tests, Figure \ref{fig:evidence_resolvability} shows the scaling of the odds ratio, calculated by comparing the $N_{\rm cw}=2$ and $N_{\rm cw}=1$ model evidence as a function of $\Phi_{12}$, when varying $\sigma_{ab}$ (left column with $N_{\rm psrs}=20$) and $N_{\rm psrs}$ (right column with $\sigma_{ab}=1$). From the top row, as expected, the resolution capability (where $N_{\rm cw}^{\rm best}=2$ is favored) of a PTA increases with increasing $\Phi_{12}$, cross-correlation precision and $N_{\rm psrs}$. In particular, with $N_{\rm psrs}=20$ one requires $\sigma_{ab}=0.1$ to resolve two structures separated by $1.75$ FWHM ($\approx 75.51^\circ$), since all $10$ noise realizations resulted in favor of $N_{\rm cw}^{\rm best}=2$. However, the same or even $\approx 53.94^\circ$ resolution can be achieved with an array having $N_{\rm psrs}=150$ and $\sigma_{ab}=1.0$. The misidentification behavior of the two beams shown in the second row further demonstrates the transition regime where, with $N_{\rm psrs}=100$ and $\sigma_{ab}=1.0$, the two beams are resolved in the majority of noise realizations at the $1.25$ FWHM ($\approx 53.94^\circ$) separation. Note that we do not explicitly show results of $N_{\rm psrs}=100$ with varying $\sigma_{ab}$ since apart from the inferred range of odds ratio, the scaling relation agrees with the results of $N_{\rm psrs}=20$ for both single and two beam tests.

\section{Realistic PTA simulation test with Gaussian beam framework} \label{sec:results_realistic_PTA}

As a final step, we test our transdimensional anisotropic Gaussian beam framework on a realistic PTA. The details of the simulation are outlined in Section \ref{sec:simulations} with the parameters of the injected CW given in Table \ref{table:all_injections}. The priors on the tdegree and Gaussian beam parameters are the same as in idealistic simulations, with a uniform prior for $\log_{10}A_{\rm iso}\in[-20, -9]$, motivated by NG15 GWB analysis results \citep{ng15_gwb}. 

\begin{figure}[ht!]
\includegraphics[width=0.45\textwidth]{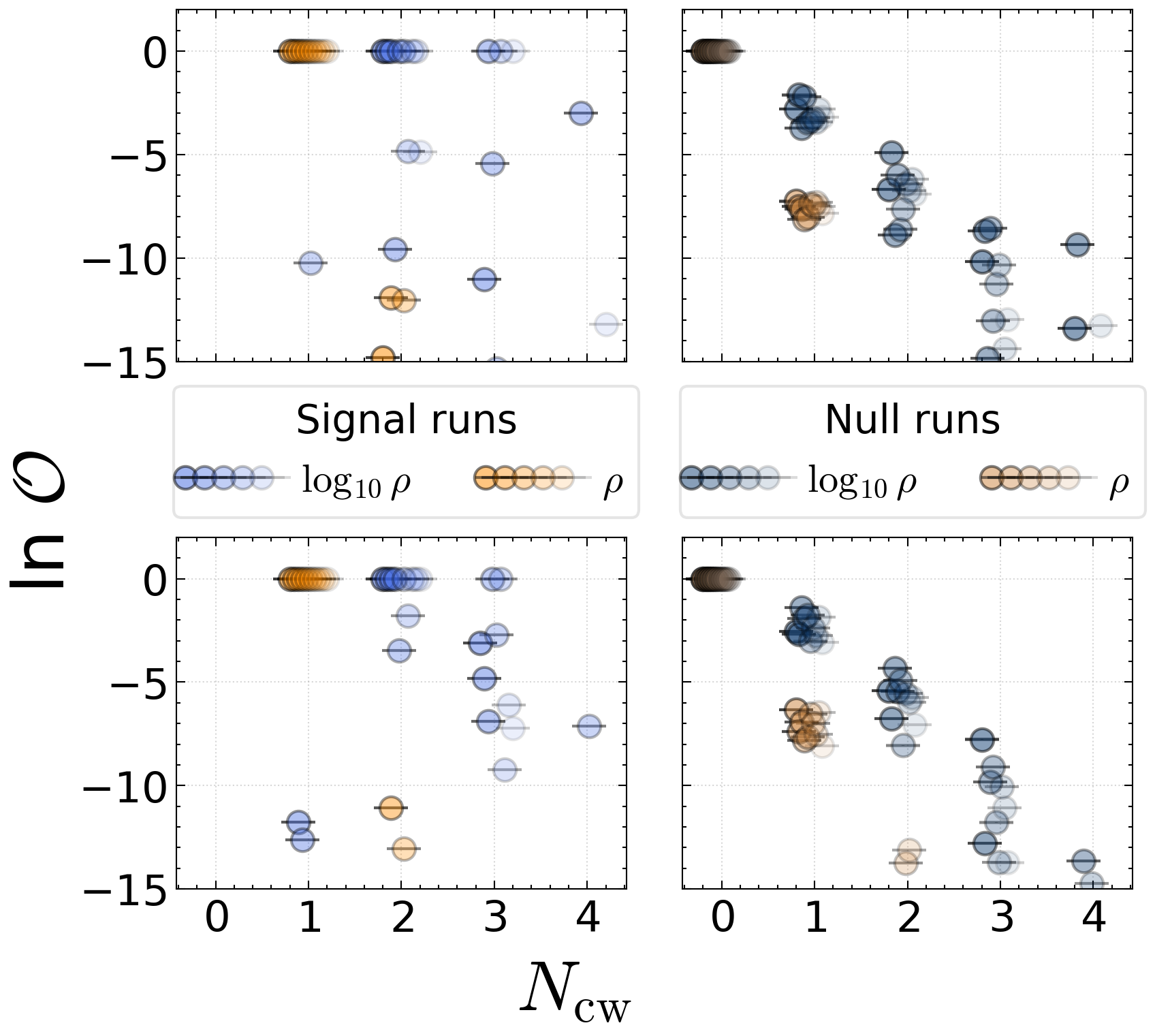}
\caption{Posterior odds ratio as a function of $N_{\rm cw}$ when implementing our transdimensional anisotropic Gaussian beam framework on $10$ unique noise realizations (shown with different marker transparency) of our realistic PTA simulation. The top and bottom rows represent the results with and without pair-covariant PFOS, while the left and right columns corresponds to signal and null simulations respectively.
\label{fig:odds_ratio_realistic}}
\end{figure}

\begin{figure}[ht!]
\includegraphics[width=0.45\textwidth]{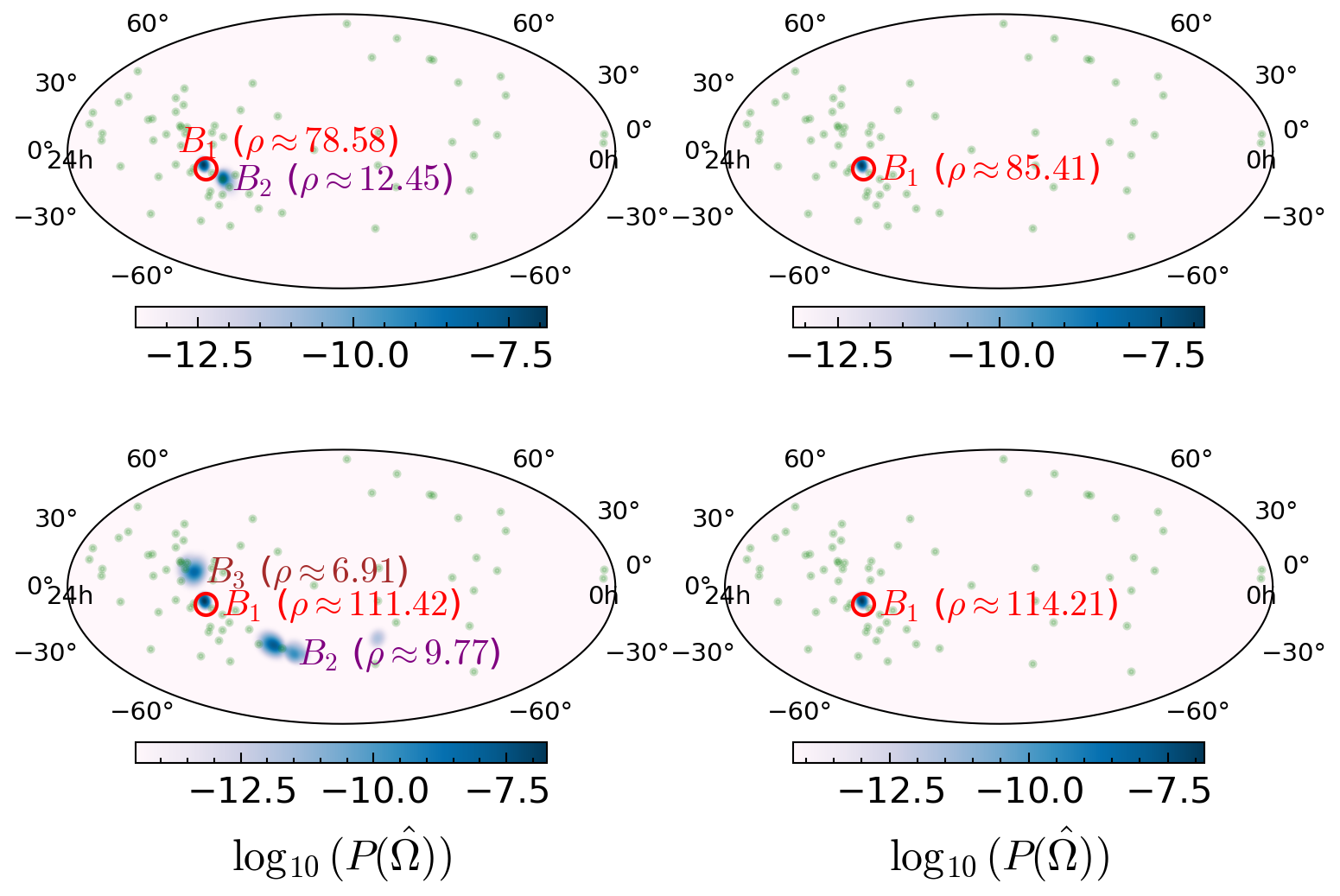}
\caption{Posterior averaged reconstructed GWB angular power distribution, when using our transdimensional Gaussian beam framework on a realistic PTA simulation. The top and bottom rows represents the results with and without pair-covariant PFOS, while the left and right columns corresponds to $\log_{10}\rho$ and linear $\rho$ parameterization respectively. We label the recovered beams with their respective S/N for better readability. The red circles on all sky-maps shows the location of injected CW, while the green dots specify the location of pulsars. The fainter blue patch on the right part of bottom left sky-map contributes to $B_3$ for that case.
\label{fig:rec_pow_realistic}}
\end{figure}

In the first column of Figure \ref{fig:odds_ratio_realistic} we plot the odds ratio as a function of $N_{\rm cw}$ for $10$ different noise realizations of our simulated dataset. Using a $\log_{10}\rho$ parameterization, we find that with and without pair-covariance the analysis favors $N_{\rm cw}^{\rm best}=2$ or $3$ depending on the noise realization. When switching to linear S/N parameterization, such that the prior follows $\rho_k \in [0,500]$ with descending ordered scheme, we observe that the inference correctly favors $N_{\rm cw}^{\rm best}=1$ for both variants of PFOS and in all $10$ realizations considered here. It is evident from the reconstructed sky-maps, shown in Figure \ref{fig:rec_pow_realistic}, that with $\log_{10}\rho$ we successfully recover the injected anisotropy as the first prominent beam, while with linear $\rho$ the first and only prominent beam. In addition, the inferred beam's S/N, width, and location are similar across different PFOS variants irrespective of the parameterization. The overfitting seen in $\log_{10}\rho$ parameterization can be attributed to the fact that we assign a higher sample density to lower S/N regions relative to the uniform prior on $\rho$. Also, NM inference recovers the injected anisotropy similar to the non-NM case, while in $\log_{10}\rho$ parameterization some beams that were overfitted in the non-NM inference are effectively canceled and no longer detected in certain realizations. 

Furthermore, we recovered $\log_{10}\sigma_1 \approx -1.79$ radians corresponding to $\sigma_1 \approx 0.93^{\circ}$ or a FWHM $\approx 2.2^{\circ}$. For comparison, the NG15 anisotropy analysis adopted $N_{\rm side}=8$ for the radiometer pixel basis corresponding to a pixel scale $\approx 7.33^{\circ}$, while $L_{\rm max}=6$ for the spherical harmonic basis corresponding to an angular scale $\approx 30^{\circ}$ \citep{ng15_anis}. This illustrates that traditional bases expansions with a fixed truncation impose a lower limit on the angular scale that can be represented, potentially limiting the angular resolution of the reconstructed sky. In contrast, our transdimensional Gaussian beam framework provides a data-driven approach towards characterizing the angular resolution of localized structures. Note that the recovered $\log_{10}\sigma_0$ posterior is pushed against its prior edge, indicating that the data favor angular scales below the adopted lower boundary of the beam width prior. A similar trend is observed with $N_{\rm side}=128$ which is expected in such a strong-signal simulation. This is because the recovery of beam width is also expected to depend on the S/N of the localized feature, since the S/N depends on both the beam strength and its angular width through the PTA response.

\begin{figure*}[ht!]
\includegraphics[width=\textwidth]{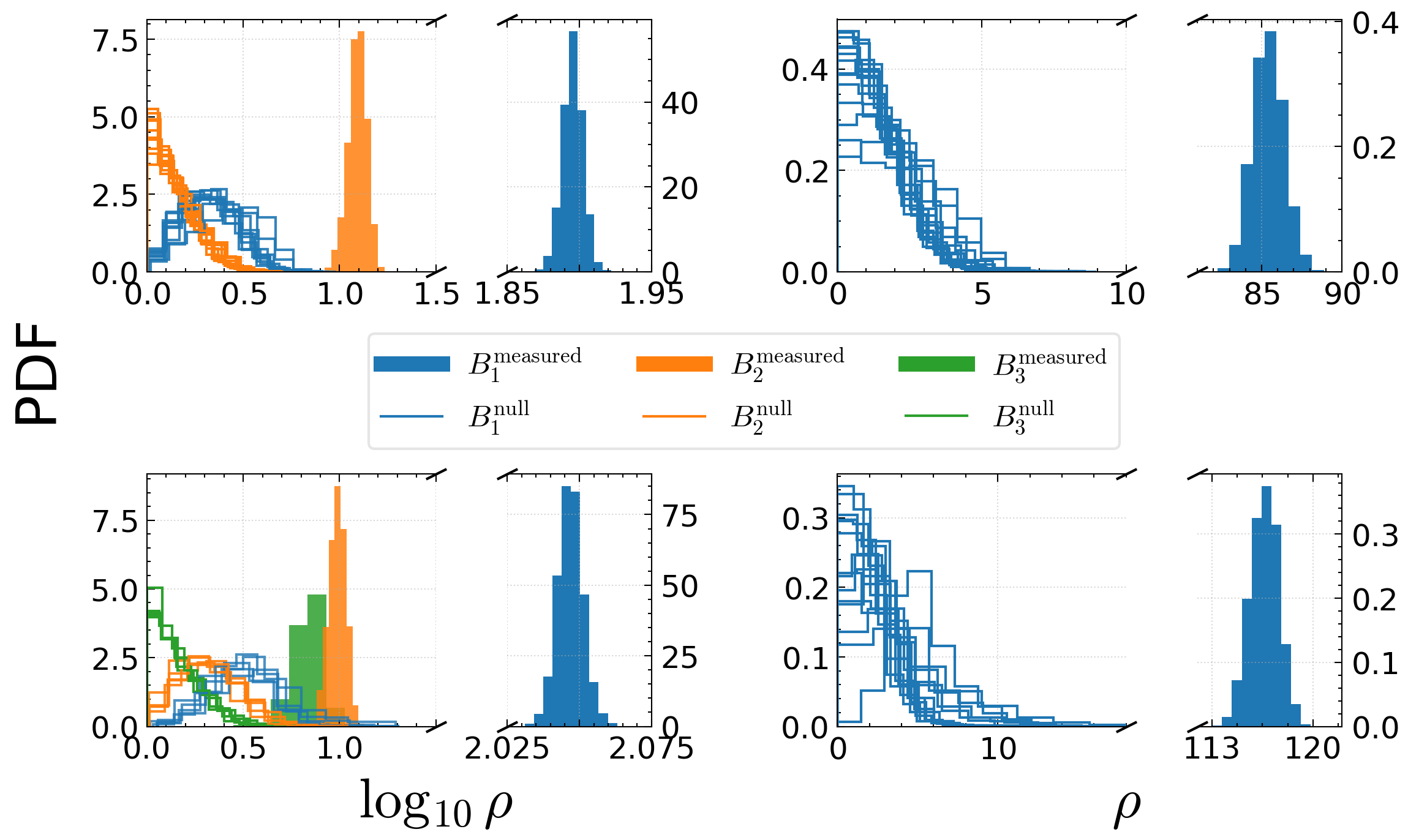}
\caption{The plot compares the measured S/N distributions of the inferred beams (step-filled histograms) against their respective null distributions (same colored step histograms) for a realistic PTA realization whose reconstructed sky-maps are shown in figure \ref{fig:rec_pow_realistic}. Additionally, $10$ same colored step histograms correspond to $10$ unique statistically isotropic realizations. The top and bottom rows represent results with and without pair-covariant PFOS, while the left and right columns shows results when using $\log_{10}\rho$ and linear $\rho$ parameterization, respectively. 
See Section \ref{sec:results_realistic_PTA} for a complete discussion.
\label{fig:null_realistic}}
\end{figure*}

Importantly, given that our null hypothesis is an isotropic GWB, we construct null S/N distributions by repeating the above analysis with $10$ statistically isotropic realizations of the realistic PTA realization whose reconstructed sky-maps are shown in Figure \ref{fig:rec_pow_realistic}. To do this, the cross-correlations are drawn from a gaussian distribution centered on the HD correlation curve with the standard deviation given by the PFOS diagonal covariance matrix $\sigma_{ab}$. As expected, from the second column of Figure \ref{fig:odds_ratio_realistic}, we observe that all $10$ unique isotropic realizations (or null simulations) favor $N_{\rm cw}^{\rm best}=0$ with and without pair-covariant PFOS. Also, the increase in odds ratio of, say, the $N_{\rm cw}=1$ model with $\log_{10}\rho$ as compared to linear $\rho$ parameterization further reflects its behavior to push for noisy models. 

However, since $N_{\rm cw}>0$ models are very discouraged in null simulation runs, we do not obtain sufficient posterior samples for the $N_{\rm cw}^{\rm best}$ model that was favored in the signal run. Consequently, null simulations can be run with a fixed-$N_{\rm cw}$ model or a transdimensional model with $N_{\rm cw} \in \mathcal{U}[N_{\rm cw}^{\rm best}, N_{\rm max}]$. Both ensure that the sampler can explore the desired $N_{\rm cw}^{\rm best}$ model with S/N prior ordering. We choose the latter to employ null simulation runs. Note that given our nested Gaussian beam model and the ghost parameter framework with \texttt{tBilby}, the posteriors for $N_{\rm cw}=2$ with $N_{\rm cw} \in \mathcal{U}[0,4]$ or $N_{\rm cw} \in \mathcal{U}[2,4]$ or fixed-$N_{\rm cw}$ are fundamentally the same. In Figure \ref{fig:null_realistic}, as expected, with both PFOS variants, and for all $10$ noise realizations, the null S/N distributions peak towards $0$ irrespective of $\log_{10}\rho$ and linear $\rho$ parameterization. Importantly, we observe that the first inferred beam has a measured S/N significantly inconsistent with the respective null in all panels, resulting in a clear detection. In addition, the inferred extra beam components when using the $\log_{10}\rho$ parameterization have measured S/N overlapping the respective nulls for the case of no pair-covariance. With pair-covariance, the measured and null S/N distributions of the second inferred beam are close, compared to those of the first detected beam. Note that in our null simulations, we did not account for the cosmic variance and the full pair-covariance matrix, both of which are expected to produce null distributions with broader tails.

\section{Discussion and Future Prospects} \label{sec:discussion}

A central motivation of this work is to develop a data-driven framework for anisotropy searches with PTAs using the \texttt{MAPS} pipeline. For traditional anisotropy bases, our idealistic simulation tests validate the Bayesian framework for \texttt{MAPS}. In particular, our model selection implementations via BF, with PSS using \texttt{PTMCMC} and Bayesian evidence comparison using \texttt{dynesty}, provides a principled way to identify $L_{\rm max}^{\rm best}$. In addition, incorporating the NM likelihood allows us to account for NM OS cross-correlation estimates. In a fully Bayesian anisotropy analysis performed at the TOA level, uncertainties in the IRN and GWB parameters are propagated by treating these parameters as free variables and marginalizing over their posterior distributions. The NM likelihood provides an analogous treatment within the \texttt{MAPS} framework (performed at the cross-correlation level), effectively marginalizing over the uncertainties in the auto- and cross-covariance estimates used in the anisotropy analysis.

We developed a novel and robust method for anisotropy searches using transdimensional Bayesian inference with Gaussian Beam components on a finely pixelized sky (see Section \ref{sec:methods_gaussian_beam_basis}). This method allows us to depart from the constraint of choosing a suitable $N_{\text{side}}$ or $L_{\text{max}}$ for PTA resolution as in traditional bases. Instead, we can allow for a much finer sky tessellation, even beyond the angular resolution limits of the PTA (like $N_{\text{side}}=64$ or $128$) and let the data decide on the small- or large-scale anisotropic structures via beam width. Additionally, the framework naturally incorporates the directional anisotropic PTA sensitivity through a sky-dependent response matrix and noise weighing via S/N reparameterization. Thus, for fixed intrinsic beam amplitude and width, beams located in pulsar-rich regions can attain a higher S/N than identical beams in less sensitive regions. The descending S/N ordering, in addition to preventing label-switching degeneracy, then provides a ranking scheme allowing the beam components to be inferred according to their measured detectability in the data. Consequently, aimed towards a data--driven approach, allowing for the resolution, location, strength, and number of anisotropic components to be identified according to the noise or signal in the PTA while retaining sensitivity to signals across the sky. In addition, this method naturally ensures the positivity of the sky with $A_k \longleftrightarrow \rho_k$ parameterization, where $k$ represents a component. Although SSH basis also ensures sky positivity, it suffers from multi-modalities in $\{b_{lm}\}$ coefficients (discussed in Section \ref{sec:methods_SSH_basis} and detailed in \citet{BLIP}) as seen in Figure \ref{fig:corner_SSH} of section \ref{sec:results_trad_basis} where Metropolis-Hasting algorithms stuck at local maxima.

The idealistic and realistic simulation tests validate our transdimensional Bayesian framework with the Gaussian beam components as the GWB map making method. With the former, a series of controlled injection studies demonstrated that the performance of the Gaussian beam model is governed by two distinct aspects of anisotropy inference: the detectability of anisotropic structure and the ability to resolve multiple spatial components. Both depend on the precision of the cross-correlations and $N_{\rm psrs}$ in the PTA (see Figures \ref{fig:evidence_detectability}, \ref{fig:evidence_resolvability}). Note that these aspects also depend on the pulsar sky distribution and that our idealistic simulations contain a uniform distribution of the pulsars in the sky. Also, the scaling relations seen in these tests reflect our assumption of identical pulsars (i.e. having the same $\sigma_{ab}$ for all pulsar-pairs) and that this behavior will change for a real PTA. 

On a final note on the resolution tests, we compared our results with a realistic simulation as described in Section \ref{sec:simulations} but without the CW injection. Among the $14$ frequency components, the $2^{\rm nd}$ frequency bin provides the largest number of pulsars ($13$) and unique pulsar-pairs ($44$) with a per-frequency amplitude scaled $\sigma_{ab}\leq1.0$. This suggests that the current level of NG15 sensitivity is insufficient to reliably resolve two structures separated by $2$ FWHM ($\approx 86.29^{\circ}$ angular separation) and that $\geq40$ pulsars are required with pairs having $\sigma_{ab}\leq1.0$ to achieve this resolution. However, this comparison and the $40$ pulsar threshold should be interpreted as a benchmark rather than as a direct measurement of the angular resolution of the current NG15 PTA. Real PTAs have non-uniform pulsar-distributions and heterogeneous cross-correlation precision, resulting in a non-uniform sensitivity to anisotropic structures.

Finally, with realistic simulation tests, we demonstrated the prior sensitivity to model selection with $\log_{10} \rho$ parameterization where a linear $\rho$ parameterization does not show overfitting. To address $\log_{10}\rho$ behavior and, more importantly, to propose a more general assessment of detection significance irrespective of the choice of S/N parameterization, we demonstrated the construction of null S/N distributions in this method. Together, our results illustrate that our Gaussian beam framework with \texttt{tBilby} compatibility provides a comprehensive framework for anisotropy searches by incorporating; model selection, parameter estimation, and detection significance via null-hypothesis testing.

We believe that there are several aspects in which this project can be extended. One way is generalizing our Gaussian beam framework to allow for a multi-frequency analysis. In this setup, the PFOS cross-correlations with shape ($N_{\text{freq}} \times N_{cc}$) will be modeled by Equation \ref{eq:matrix_general_orf} with the angular power decomposition given by,

\begin{equation}
    \begin{aligned}
        P&(\hat{\Omega}, \bm{f}) = P_{\text{iso}} S(\bm{f},\gamma_{\text{iso}}) + P_{\text{anis}}(\hat{\Omega}) S(\bm{f}, \gamma_{\text{anis}}) \\
        &= A_{\text{iso}} S(\bm{f},\gamma_{\text{iso}}) + S(\bm{f}, \gamma_{\text{anis}}) \left[\sum_k^{N_{\text{cw}}} A_k B_k(\hat{\Omega}) \right]_{i=1}^{N_{\text{freq}}}
    \end{aligned}\label{eq:MF_gb}
\end{equation}

In the above equation, $S(\bm{f}, \gamma_{\text{iso}})$ and $S(\bm{f}, \gamma_{\text{anis}})$ are power-law spectral shapes that, combined with their respective amplitudes, characterize the spectral evolution of the isotropic and anisotropic components, respectively. In addition, the superposition of transdimensional Gaussian beams, for each frequency bin, characterizes the spatial distribution of anisotropic structures at each frequency. In a single inference, such a broadband anisotropy analysis would coherently combine information across frequency bins and jointly investigate the spatial and spectral evolution of anisotropic structures with frequency. Note that the above model would require multiple transdimensional degree parameters, one for each frequency, thereby increasing the dimensionality of the model. We leave this extension for future work along with the exploration of methods to reduce the associated computational cost.

The other involves generalizing the model by relaxing the ``Gaussian" assumption of the beam components. There are two ways of doing this: with a Gaussian beam mixture model (GBMM) and with an elliptical beam model. In the former, we allow each individual beam component to be represented as a sum of Gaussian's with weights $w$ such as the GWB angular power distribution would take the following form,

\begin{equation}
    \begin{aligned}
        &P(\hat{\Omega}) = A_{\rm iso} + \sum_{k=1}^{N_{\rm cw}} A_k \left[\sum_{i=1}^{N_b} w_{k,i} B_{k,i}(\hat{\Omega}) \right] \\
        &\text{where,} \quad B_{k,i} (\hat{\Omega}) = \frac{1}{\mathcal{Z}_{k,i}} \exp\left(- \frac{\Theta_k^2(\hat{\Omega})}{2\sigma_{k,i}^{2}}\right)
    \end{aligned} \label{eq:beam_GMM}
\end{equation}

Here, $N_b$ denotes the number of additive Gaussian beams for a given beam component $k$. Note that for a given $k$, the amplitude (and hence S/N) and location are shared by all additive terms. This ensures maintaining individuality of each anisotropic component, while $\sigma_{k,i}$ allowing each additive Gaussian to have its own spread. Also, the above model is a nested transdimensional inference problem where, in addition to $N_{\rm cw}$, $N_b$ is also a tdegree parameter for a given $k$. A potential challenge is to choose the $\sigma_i$ priors, such as a set of ordered priors, ensuring that each additive term does not collapse into similar values. Since each additive term has different widths, a natural choice is reporting the weighted average of individual beam spread $\sigma_i$'s to quantify the resolution of a given component. Importantly, using a weight parameter $w_i \in [0, 1]$ for each additive term allows the data to decide which beam $B_i$ contributes the most to the reconstruction of $k^{\rm th}$ anisotropic component. Not including weights would give equal contributions to every additive term, potentially biasing the reconstruction when the $\sigma_i$'s are significantly different. The second way to relaxing the ``Gaussian" assumption is to use elliptical beams where for a given component the beam spread will be quantified by it's semi-minor axis $\sigma_{\rm x}$ and semi-major axis $\sigma_{\rm y}$. The parameter $\psi$ will then allow the data to decide the orientation of the beam reconstruction. Although an elliptical beam model would significantly reduce the parameter space compared to the GBMM, the performance and reliability of both models require scrutiny, and we leave this exploration as a future prospect.

Finally, we note that our transdimensional Gaussian beam framework is not just restricted to work with the cross-correlation likelihood given in equation \ref{eq:likelihood}. An important extension of this work incorporates our model into a TOA-level likelihood, providing a path towards a fully Bayesian search for GWB anisotropy. With particular focus on improving the computational efficiency needed to make the analysis practical for current and future PTA datasets.

\section{Acknowledgment}

We thank Shashwat C. Sardesai, Taha Moursy, Zach Zelensky, Deepali Agarwal, and Dieu Nguyen for helpful discussions. The results in this paper were produced using the computational resources provided by the High Performance Computing Center (HPCC) at Texas Tech, and we are grateful for their support.

\bibliography{bibliography}{}

@article{anis_pol,
doi = {10.3847/1538-4357/ac9836},
url = {https://doi.org/10.3847/1538-4357/ac9836},
year = {2022},
month = {dec},
publisher = {The American Astronomical Society},
volume = {940},
number = {2},
pages = {173},
author = {Pol, Nihan and Taylor, Stephen R. and Romano, Joseph D.},
title = {Forecasting Pulsar Timing Array Sensitivity to Anisotropy in the Stochastic Gravitational Wave Background},
journal = {The Astrophysical Journal}
}

@article{anis_taha,
    author = "Moursy, Taha T. and others",
    title = "{Pulsar Timing Array Sensitivity to Anisotropy: Empirical Sensitivity Curves, Scaling Relations, and the Multi-Resolution Pixel Basis}",
    eprint = "2608.09781",
    archivePrefix = "arXiv",
    primaryClass = "astro-ph.IM",
    month = "8",
    year = "2026"
}

@misc{anis_kyle,
      title={Mapping the Gravitational-wave Background Across the Spectrum with a Next-Generation Anisotropic Per-frequency Optimal Statistic}, 
      author={Kyle A. Gersbach and Stephen R. Taylor and Bence Bécsy and Anna-Malin Lemke and Andrea Mitridate and Nihan Pol},
      year={2025},
      eprint={2509.07090},
      archivePrefix={arXiv},
      primaryClass={astro-ph.IM},
      url={https://arxiv.org/abs/2509.07090}, 
}

@article{anis_mingarelli,
  title = {Characterizing gravitational wave stochastic background anisotropy with pulsar timing arrays},
  author = {Mingarelli, C. M. F. and Sidery, T. and Mandel, I. and Vecchio, A.},
  journal = {Phys. Rev. D},
  volume = {88},
  issue = {6},
  pages = {062005},
  numpages = {17},
  year = {2013},
  month = {Sep},
  publisher = {American Physical Society},
  doi = {10.1103/PhysRevD.88.062005},
  url = {https://link.aps.org/doi/10.1103/PhysRevD.88.062005}
}

@article{anis_taylor_2013,
  title = {Searching for anisotropic gravitational-wave backgrounds using pulsar timing arrays},
  author = {Taylor, Stephen R. and Gair, Jonathan R.},
  journal = {Phys. Rev. D},
  volume = {88},
  issue = {8},
  pages = {084001},
  numpages = {25},
  year = {2013},
  month = {Oct},
  publisher = {American Physical Society},
  doi = {10.1103/PhysRevD.88.084001},
  url = {https://link.aps.org/doi/10.1103/PhysRevD.88.084001}
}

@article{anis_taylor_2015,
  title = {Limits on Anisotropy in the Nanohertz Stochastic Gravitational Wave Background},
  author = {Taylor, S. R. and Mingarelli, C. M. F. and Gair, J. R. and Sesana, A. and Theureau, G. and Babak, S. and Bassa, C. G. and Brem, P. and Burgay, M. and Caballero, R. N. and Champion, D. J. and Cognard, I. and Desvignes, G. and Guillemot, L. and Hessels, J. W. T. and Janssen, G. H. and Karuppusamy, R. and Kramer, M. and Lassus, A. and Lazarus, P. and Lentati, L. and Liu, K. and Os\l{}owski, S. and Perrodin, D. and Petiteau, A. and Possenti, A. and Purver, M. B. and Rosado, P. A. and Sanidas, S. A. and Smits, R. and Stappers, B. and Tiburzi, C. and van Haasteren, R. and Vecchio, A. and Verbiest, J. P. W.},
  collaboration = {EPTA Collaboration},
  journal = {Phys. Rev. Lett.},
  volume = {115},
  issue = {4},
  pages = {041101},
  numpages = {6},
  year = {2015},
  month = {Jul},
  publisher = {American Physical Society},
  doi = {10.1103/PhysRevLett.115.041101},
  url = {https://link.aps.org/doi/10.1103/PhysRevLett.115.041101}
}

@article{anis_taylor_2020,
  title = {From bright binaries to bumpy backgrounds: Mapping realistic gravitational wave skies with pulsar-timing arrays},
  author = {Taylor, Stephen R. and van Haasteren, Rutger and Sesana, Alberto},
  journal = {Phys. Rev. D},
  volume = {102},
  issue = {8},
  pages = {084039},
  numpages = {17},
  year = {2020},
  month = {Oct},
  publisher = {American Physical Society},
  doi = {10.1103/PhysRevD.102.084039},
  url = {https://link.aps.org/doi/10.1103/PhysRevD.102.084039}
}

@article{anis_thrane,
  title = {Probing the anisotropies of a stochastic gravitational-wave background using a network of ground-based laser interferometers},
  author = {Thrane, Eric and Ballmer, Stefan and Romano, Joseph D. and Mitra, Sanjit and Talukder, Dipongkar and Bose, Sukanta and Mandic, Vuk},
  journal = {Phys. Rev. D},
  volume = {80},
  issue = {12},
  pages = {122002},
  numpages = {21},
  year = {2009},
  month = {Dec},
  publisher = {American Physical Society},
  doi = {10.1103/PhysRevD.80.122002},
  url = {https://link.aps.org/doi/10.1103/PhysRevD.80.122002}
}

@misc{anis_daniel,
      title={Directional Anisotropic Sensitivity Curves for Pulsar Timing Arrays}, 
      author={Daniel J. Oliver and Jeffrey S. Hazboun and Martine Maggi and Jeremy G. Baier and Kyle E. Gourlie},
      year={2026},
      eprint={2608.00250},
      archivePrefix={arXiv},
      primaryClass={astro-ph.IM},
      url={https://arxiv.org/abs/2608.00250}, 
}

@misc{anis_semenzato,
      title={Bias from small-scale leakage in Pulsar Timing Array maps}, 
      author={Federico Semenzato and Nicola Bellomo and Alvise Raccanelli and Chiara M. F. Mingarelli},
      year={2026},
      eprint={2510.24857},
      archivePrefix={arXiv},
      primaryClass={astro-ph.IM},
      url={https://arxiv.org/abs/2510.24857}, 
}

@misc{anis_deepali,
      title={Addressing leakage and mode suppression in angular power spectrum estimation for gravitational-wave backgrounds using pulsar timing arrays}, 
      author={Deepali Agarwal and Joseph D. Romano and Yacine Ali-Haïmoud and Tristan L. Smith},
      year={2026},
      eprint={2602.20075},
      archivePrefix={arXiv},
      primaryClass={gr-qc},
      url={https://arxiv.org/abs/2602.20075}, 
}

@article{anis_grunthal,
	author = {{Grunthal, Kathrin} and {Champion, David J.} and {Thrane, Eric} and {Nathan, Rowina S.} and {Kramer, Michael} and {Miles, Matthew T.}},
	title = {Optimising gravitational-wave sky maps for pulsar timing arrays},
	DOI= "10.1051/0004-6361/202557896",
	url= "https://doi.org/10.1051/0004-6361/202557896",
	journal = {A\&A},
	year = 2026,
	volume = 706,
	pages = "A352",
}

@article{BLIP,
    author = {Banagiri, Sharan and Criswell, Alexander and Kuan, Tommy and Mandic, Vuk and Romano, Joseph D and Taylor, Stephen R},
    title = {Mapping the gravitational-wave sky with LISA: a Bayesian spherical harmonic approach},
    journal = {Monthly Notices of the Royal Astronomical Society},
    volume = {507},
    number = {4},
    pages = {5451-5462},
    year = {2021},
    month = {09},
    issn = {0035-8711},
    doi = {10.1093/mnras/stab2479},
    url = {https://doi.org/10.1093/mnras/stab2479},
    eprint = {https://academic.oup.com/mnras/article-pdf/507/4/5451/40396759/stab2479.pdf},
}

@article{gwb_gair,
  title = {Mapping gravitational-wave backgrounds using methods from CMB analysis: Application to pulsar timing arrays},
  author = {Gair, Jonathan and Romano, Joseph D. and Taylor, Stephen and Mingarelli, Chiara M. F.},
  journal = {Phys. Rev. D},
  volume = {90},
  issue = {8},
  pages = {082001},
  numpages = {44},
  year = {2014},
  month = {Oct},
  publisher = {American Physical Society},
  doi = {10.1103/PhysRevD.90.082001},
  url = {https://link.aps.org/doi/10.1103/PhysRevD.90.082001}
}

@ARTICLE{defiant,
   title={Spatial and spectral characterization of the gravitational-wave background with the PTA optimal statistic},
   volume={111},
   ISSN={2470-0029},
   url={http://dx.doi.org/10.1103/PhysRevD.111.023027},
   DOI={10.1103/physrevd.111.023027},
   number={2},
   journal={Physical Review D},
   publisher={American Physical Society (APS)},
   author={Gersbach, Kyle A. and Taylor, Stephen R. and Meyers, Patrick M. and Romano, Joseph D.},
   year={2025},
   month=jan }

@article{NMOS,
  title = {Noise-marginalized optimal statistic: A robust hybrid frequentist-Bayesian statistic for the stochastic gravitational-wave background in pulsar timing arrays},
  author = {Vigeland, Sarah J. and Islo, Kristina and Taylor, Stephen R. and Ellis, Justin A.},
  journal = {Phys. Rev. D},
  volume = {98},
  issue = {4},
  pages = {044003},
  numpages = {8},
  year = {2018},
  month = {Aug},
  publisher = {American Physical Society},
  doi = {10.1103/PhysRevD.98.044003},
  url = {https://link.aps.org/doi/10.1103/PhysRevD.98.044003}
}

@ARTICLE{OS_Chamberlin_2015,
  title = {Time-domain implementation of the optimal cross-correlation statistic for stochastic gravitational-wave background searches in pulsar timing data},
  author = {Chamberlin, Sydney J. and Creighton, Jolien D. E. and Siemens, Xavier and Demorest, Paul and Ellis, Justin and Price, Larry R. and Romano, Joseph D.},
  journal = {Phys. Rev. D},
  volume = {91},
  issue = {4},
  pages = {044048},
  numpages = {13},
  year = {2015},
  month = {Feb},
  publisher = {American Physical Society},
  doi = {10.1103/PhysRevD.91.044048},
  url = {https://link.aps.org/doi/10.1103/PhysRevD.91.044048}
}

@article{OS_Demorest_2013,
doi = {10.1088/0004-637X/762/2/94},
url = {https://doi.org/10.1088/0004-637X/762/2/94},
year = {2012},
month = {dec},
publisher = {The American Astronomical Society},
volume = {762},
number = {2},
pages = {94},
author = {Demorest, P. B. and Ferdman, R. D. and Gonzalez, M. E. and Nice, D. and Ransom, S. and Stairs, I. H. and Arzoumanian, Z. and Brazier, A. and Burke-Spolaor, S. and Chamberlin, S. J. and Cordes, J. M. and Ellis, J. and Finn, L. S. and Freire, P. and Giampanis, S. and Jenet, F. and Kaspi, V. M. and Lazio, J. and Lommen, A. N. and McLaughlin, M. and Palliyaguru, N. and Perrodin, D. and Shannon, R. M. and Siemens, X. and Stinebring, D. and Swiggum, J. and Zhu, W. W.},
title = {LIMITS ON THE STOCHASTIC GRAVITATIONAL WAVE BACKGROUND FROM THE NORTH AMERICAN NANOHERTZ OBSERVATORY FOR GRAVITATIONAL WAVES},
journal = {The Astrophysical Journal}
}

@article{OS_Anholm_2008,
  title = {Optimal strategies for gravitational wave stochastic background searches in pulsar timing data},
  author = {Anholm, Melissa and Ballmer, Stefan and Creighton, Jolien D. E. and Price, Larry R. and Siemens, Xavier},
  journal = {Phys. Rev. D},
  volume = {79},
  issue = {8},
  pages = {084030},
  numpages = {19},
  year = {2009},
  month = {Apr},
  publisher = {American Physical Society},
  doi = {10.1103/PhysRevD.79.084030},
  url = {https://link.aps.org/doi/10.1103/PhysRevD.79.084030}
}

@article{ng15_dataset,
doi = {10.3847/2041-8213/acda9a},
url = {https://doi.org/10.3847/2041-8213/acda9a},
year = {2023},
month = {jun},
publisher = {The American Astronomical Society},
volume = {951},
number = {1},
pages = {L9},
author = {Agazie, Gabriella and Alam, Md Faisal and Anumarlapudi, Akash and Archibald, Anne M. and Arzoumanian, Zaven and Baker, Paul T. and Blecha, Laura and Bonidie, Victoria and Brazier, Adam and Brook, Paul R. and Burke-Spolaor, Sarah and Bécsy, Bence and Chapman, Christopher and Charisi, Maria and Chatterjee, Shami and Cohen, Tyler and Cordes, James M. and Cornish, Neil J. and Crawford, Fronefield and Cromartie, H. Thankful and Crowter, Kathryn and DeCesar, Megan E. and Demorest, Paul B. and Dolch, Timothy and Drachler, Brendan and Ferrara, Elizabeth C. and Fiore, William and Fonseca, Emmanuel and Freedman, Gabriel E. and Garver-Daniels, Nate and Gentile, Peter A. and Glaser, Joseph and Good, Deborah C. and Gültekin, Kayhan and Hazboun, Jeffrey S. and Jennings, Ross J. and Jessup, Cody and Johnson, Aaron D. and Jones, Megan L. and Kaiser, Andrew R. and Kaplan, David L. and Kelley, Luke Zoltan and Kerr, Matthew and Key, Joey S. and Kuske, Anastasia and Laal, Nima and Lam, Michael T. and Lamb, William G. and W. Lazio, T. Joseph and Lewandowska, Natalia and Lin, Ye and Liu, Tingting and Lorimer, Duncan R. and Luo, Jing and Lynch, Ryan S. and Ma, Chung-Pei and Madison, Dustin R. and Maraccini, Kaleb and McEwen, Alexander and McKee, James W. and McLaughlin, Maura A. and McMann, Natasha and Meyers, Bradley W. and Mingarelli, Chiara M. F. and Mitridate, Andrea and Ng, Cherry and Nice, David J. and Ocker, Stella Koch and Olum, Ken D. and Panciu, Elisa and Pennucci, Timothy T. and Perera, Benetge B. P. and Pol, Nihan S. and Radovan, Henri A. and Ransom, Scott M. and Ray, Paul S. and Romano, Joseph D. and Salo, Laura and Sardesai, Shashwat C. and Schmiedekamp, Carl and Schmiedekamp, Ann and Schmitz, Kai and Shapiro-Albert, Brent J. and Siemens, Xavier and Simon, Joseph and Siwek, Magdalena S. and Stairs, Ingrid H. and Stinebring, Daniel R. and Stovall, Kevin and Susobhanan, Abhimanyu and Swiggum, Joseph K. and Taylor, Stephen R. and Turner, Jacob E. and Unal, Caner and Vallisneri, Michele and Vigeland, Sarah J. and Wahl, Haley M. and Wang, Qiaohong and Witt, Caitlin A. and Young, Olivia and The NANOGrav Collaboration},
title = {The NANOGrav 15 yr Data Set: Observations and Timing of 68 Millisecond Pulsars},
journal = {The Astrophysical Journal Letters}
}

@article{ng15_gwb,
doi = {10.3847/2041-8213/acdac6},
url = {https://doi.org/10.3847/2041-8213/acdac6},
year = {2023},
month = {jun},
publisher = {The American Astronomical Society},
volume = {951},
number = {1},
pages = {L8},
author = {Agazie, Gabriella and Anumarlapudi, Akash and Archibald, Anne M. and Arzoumanian, Zaven and Baker, Paul T. and Bécsy, Bence and Blecha, Laura and Brazier, Adam and Brook, Paul R. and Burke-Spolaor, Sarah and Burnette, Rand and Case, Robin and Charisi, Maria and Chatterjee, Shami and Chatziioannou, Katerina and Cheeseboro, Belinda D. and Chen, Siyuan and Cohen, Tyler and Cordes, James M. and Cornish, Neil J. and Crawford, Fronefield and Cromartie, H. Thankful and Crowter, Kathryn and Cutler, Curt J. and DeCesar, Megan E. and DeGan, Dallas and Demorest, Paul B. and Deng, Heling and Dolch, Timothy and Drachler, Brendan and Ellis, Justin A. and Ferrara, Elizabeth C. and Fiore, William and Fonseca, Emmanuel and Freedman, Gabriel E. and Garver-Daniels, Nate and Gentile, Peter A. and Gersbach, Kyle A. and Glaser, Joseph and Good, Deborah C. and Gültekin, Kayhan and Hazboun, Jeffrey S. and Hourihane, Sophie and Islo, Kristina and Jennings, Ross J. and Johnson, Aaron D. and Jones, Megan L. and Kaiser, Andrew R. and Kaplan, David L. and Kelley, Luke Zoltan and Kerr, Matthew and Key, Joey S. and Klein, Tonia C. and Laal, Nima and Lam, Michael T. and Lamb, William G. and W. Lazio, T. Joseph and Lewandowska, Natalia and Littenberg, Tyson B. and Liu, Tingting and Lommen, Andrea and Lorimer, Duncan R. and Luo, Jing and Lynch, Ryan S. and Ma, Chung-Pei and Madison, Dustin R. and Mattson, Margaret A. and McEwen, Alexander and McKee, James W. and McLaughlin, Maura A. and McMann, Natasha and Meyers, Bradley W. and Meyers, Patrick M. and Mingarelli, Chiara M. F. and Mitridate, Andrea and Natarajan, Priyamvada and Ng, Cherry and Nice, David J. and Ocker, Stella Koch and Olum, Ken D. and Pennucci, Timothy T. and Perera, Benetge B. P. and Petrov, Polina and Pol, Nihan S. and Radovan, Henri A. and Ransom, Scott M. and Ray, Paul S. and Romano, Joseph D. and Sardesai, Shashwat C. and Schmiedekamp, Ann and Schmiedekamp, Carl and Schmitz, Kai and Schult, Levi and Shapiro-Albert, Brent J. and Siemens, Xavier and Simon, Joseph and Siwek, Magdalena S. and Stairs, Ingrid H. and Stinebring, Daniel R. and Stovall, Kevin and Sun, Jerry P. and Susobhanan, Abhimanyu and Swiggum, Joseph K. and Taylor, Jacob and Taylor, Stephen R. and Turner, Jacob E. and Unal, Caner and Vallisneri, Michele and van Haasteren, Rutger and Vigeland, Sarah J. and Wahl, Haley M. and Wang, Qiaohong and Witt, Caitlin A. and Young, Olivia and The NANOGrav Collaboration},
title = {The NANOGrav 15 yr Data Set: Evidence for a Gravitational-wave Background},
journal = {The Astrophysical Journal Letters}
}

@article{ng15_anis,
doi = {10.3847/2041-8213/acf4fd},
url = {https://doi.org/10.3847/2041-8213/acf4fd},
year = {2023},
month = {oct},
publisher = {The American Astronomical Society},
volume = {956},
number = {1},
pages = {L3},
author = {Agazie, Gabriella and Anumarlapudi, Akash and Archibald, Anne M. and Arzoumanian, Zaven and Baker, Paul T. and Bécsy, Bence and Blecha, Laura and Brazier, Adam and Brook, Paul R. and Burke-Spolaor, Sarah and Casey-Clyde, J. Andrew and Charisi, Maria and Chatterjee, Shami and Cohen, Tyler and Cordes, James M. and Cornish, Neil J. and Crawford, Fronefield and Cromartie, H. Thankful and Crowter, Kathryn and DeCesar, Megan E. and Demorest, Paul B. and Dolch, Timothy and Drachler, Brendan and Ferrara, Elizabeth C. and Fiore, William and Fonseca, Emmanuel and Freedman, Gabriel E. and Gardiner, Emiko and Garver-Daniels, Nate and Gentile, Peter A. and Glaser, Joseph and Good, Deborah C. and Gültekin, Kayhan and Hazboun, Jeffrey S. and Jennings, Ross J. and Johnson, Aaron D. and Jones, Megan L. and Kaiser, Andrew R. and Kaplan, David L. and Kelley, Luke Zoltan and Kerr, Matthew and Key, Joey S. and Laal, Nima and Lam, Michael T. and Lamb, William G. and W. Lazio, T. Joseph and Lewandowska, Natalia and Liu, Tingting and Lorimer, Duncan R. and Luo, Jing and Lynch, Ryan S. and Ma, Chung-Pei and Madison, Dustin R. and McEwen, Alexander and McKee, James W. and McLaughlin, Maura A. and McMann, Natasha and Meyers, Bradley W. and Mingarelli, Chiara M. F. and Mitridate, Andrea and Ng, Cherry and Nice, David J. and Ocker, Stella Koch and Olum, Ken D. and Pennucci, Timothy T. and Perera, Benetge B. P. and Pol, Nihan S. and Radovan, Henri A. and Ransom, Scott M. and Ray, Paul S. and Romano, Joseph D. and Sardesai, Shashwat C. and Schmiedekamp, Ann and Schmiedekamp, Carl and Schmitz, Kai and Schult, Levi and Shapiro-Albert, Brent J. and Siemens, Xavier and Simon, Joseph and Siwek, Magdalena S. and Stairs, Ingrid H. and Stinebring, Daniel R. and Stovall, Kevin and Susobhanan, Abhimanyu and Swiggum, Joseph K. and Taylor, Stephen R. and Turner, Jacob E. and Unal, Caner and Vallisneri, Michele and Vigeland, Sarah J. and Wahl, Haley M. and Witt, Caitlin A. and Young, Olivia},
title = {The NANOGrav 15 yr Data Set: Search for Anisotropy in the Gravitational-wave Background},
journal = {The Astrophysical Journal Letters}
}

@article{ng15_cw,
    author = "Agazie, Gabriella and others",
    collaboration = "NANOGrav",
    title = "{The NANOGrav 15 yr Data Set: Constraints on Supermassive Black Hole Binaries from the Gravitational-wave Background}",
    eprint = "2306.16220",
    archivePrefix = "arXiv",
    primaryClass = "astro-ph.HE",
    doi = "10.3847/2041-8213/ace18b",
    journal = "Astrophys. J. Lett.",
    volume = "952",
    number = "2",
    pages = "L37",
    year = "2023"
}

@article{ng15_new_physics,
doi = {10.3847/2041-8213/acdc91},
url = {https://doi.org/10.3847/2041-8213/acdc91},
year = {2023},
month = {jun},
publisher = {The American Astronomical Society},
volume = {951},
number = {1},
pages = {L11},
author = {Afzal, Adeela and Agazie, Gabriella and Anumarlapudi, Akash and Archibald, Anne M. and Arzoumanian, Zaven and Baker, Paul T. and Bécsy, Bence and Blanco-Pillado, Jose Juan and Blecha, Laura and Boddy, Kimberly K. and Brazier, Adam and Brook, Paul R. and Burke-Spolaor, Sarah and Burnette, Rand and Case, Robin and Charisi, Maria and Chatterjee, Shami and Chatziioannou, Katerina and Cheeseboro, Belinda D. and Chen, Siyuan and Cohen, Tyler and Cordes, James M. and Cornish, Neil J. and Crawford, Fronefield and Cromartie, H. Thankful and Crowter, Kathryn and Cutler, Curt J. and DeCesar, Megan E. and DeGan, Dallas and Demorest, Paul B. and Deng, Heling and Dolch, Timothy and Drachler, Brendan and von Eckardstein, Richard and Ferrara, Elizabeth C. and Fiore, William and Fonseca, Emmanuel and Freedman, Gabriel E. and Garver-Daniels, Nate and Gentile, Peter A. and Gersbach, Kyle A. and Glaser, Joseph and Good, Deborah C. and Guertin, Lydia and Gültekin, Kayhan and Hazboun, Jeffrey S. and Hourihane, Sophie and Islo, Kristina and Jennings, Ross J. and Johnson, Aaron D. and Jones, Megan L. and Kaiser, Andrew R. and Kaplan, David L. and Kelley, Luke Zoltan and Kerr, Matthew and Key, Joey S. and Laal, Nima and Lam, Michael T. and Lamb, William G. and W. Lazio, T. Joseph and Lee, Vincent S. H. and Lewandowska, Natalia and Lino dos Santos, Rafael R. and Littenberg, Tyson B. and Liu, Tingting and Lorimer, Duncan R. and Luo, Jing and Lynch, Ryan S. and Ma, Chung-Pei and Madison, Dustin R. and McEwen, Alexander and McKee, James W. and McLaughlin, Maura A. and McMann, Natasha and Meyers, Bradley W. and Meyers, Patrick M. and Mingarelli, Chiara M. F. and Mitridate, Andrea and Nay, Jonathan and Natarajan, Priyamvada and Ng, Cherry and Nice, David J. and Ocker, Stella Koch and Olum, Ken D. and Pennucci, Timothy T. and Perera, Benetge B. P. and Petrov, Polina and Pol, Nihan S. and Radovan, Henri A. and Ransom, Scott M. and Ray, Paul S. and Romano, Joseph D. and Sardesai, Shashwat C. and Schmiedekamp, Ann and Schmiedekamp, Carl and Schmitz, Kai and Schröder, Tobias and Schult, Levi and Shapiro-Albert, Brent J. and Siemens, Xavier and Simon, Joseph and Siwek, Magdalena S. and Stairs, Ingrid H. and Stinebring, Daniel R. and Stovall, Kevin and Stratmann, Peter and Sun, Jerry P. and Susobhanan, Abhimanyu and Swiggum, Joseph K. and Taylor, Jacob and Taylor, Stephen R. and Trickle, Tanner and Turner, Jacob E. and Unal, Caner and Vallisneri, Michele and Verma, Sonali and Vigeland, Sarah J. and Wahl, Haley M. and Wang, Qiaohong and Witt, Caitlin A. and Wright, David and Young, Olivia and Zurek, Kathryn M. and The NANOGrav Collaboration},
title = {The NANOGrav 15 yr Data Set: Search for Signals from New Physics},
journal = {The Astrophysical Journal Letters}
}

@ARTICLE{EPTA_GWB,
       author = {{EPTA Collaboration} and {InPTA Collaboration} and {Antoniadis}, J. and {Arumugam}, P. and {Arumugam}, S. and {Babak}, S. and {Bagchi}, M. and {Bak Nielsen}, A.-S. and {Bassa}, C.~G. and {Bathula}, A. and {Berthereau}, A. and {Bonetti}, M. and {Bortolas}, E. and {Brook}, P.~R. and {Burgay}, M. and {Caballero}, R.~N. and {Chalumeau}, A. and {Champion}, D.~J. and {Chanlaridis}, S. and {Chen}, S. and {Cognard}, I. and {Dandapat}, S. and {Deb}, D. and {Desai}, S. and {Desvignes}, G. and {Dhanda-Batra}, N. and {Dwivedi}, C. and {Falxa}, M. and {Ferdman}, R.~D. and {Franchini}, A. and {Gair}, J.~R. and {Goncharov}, B. and {Gopakumar}, A. and {Graikou}, E. and {Grie{\ss}meier}, J.-M. and {Guillemot}, L. and {Guo}, Y.~J. and {Gupta}, Y. and {Hisano}, S. and {Hu}, H. and {Iraci}, F. and {Izquierdo-Villalba}, D. and {Jang}, J. and {Jawor}, J. and {Janssen}, G.~H. and {Jessner}, A. and {Joshi}, B.~C. and {Kareem}, F. and {Karuppusamy}, R. and {Keane}, E.~F. and {Keith}, M.~J. and {Kharbanda}, D. and {Kikunaga}, T. and {Kolhe}, N. and {Kramer}, M. and {Krishnakumar}, M.~A. and {Lackeos}, K. and {Lee}, K.~J. and {Liu}, K. and {Liu}, Y. and {Lyne}, A.~G. and {McKee}, J.~W. and {Maan}, Y. and {Main}, R.~A. and {Mickaliger}, M.~B. and {Ni{\c{t}}u}, I.~C. and {Nobleson}, K. and {Paladi}, A.~K. and {Parthasarathy}, A. and {Perera}, B.~B.~P. and {Perrodin}, D. and {Petiteau}, A. and {Porayko}, N.~K. and {Possenti}, A. and {Prabu}, T. and {Quelquejay Leclere}, H. and {Rana}, P. and {Samajdar}, A. and {Sanidas}, S.~A. and {Sesana}, A. and {Shaifullah}, G. and {Singha}, J. and {Speri}, L. and {Spiewak}, R. and {Srivastava}, A. and {Stappers}, B.~W. and {Surnis}, M. and {Susarla}, S.~C. and {Susobhanan}, A. and {Takahashi}, K. and {Tarafdar}, P. and {Theureau}, G. and {Tiburzi}, C. and {van der Wateren}, E. and {Vecchio}, A. and {Venkatraman Krishnan}, V. and {Verbiest}, J.~P.~W. and {Wang}, J. and {Wang}, L. and {Wu}, Z.},
        title = "{The second data release from the European Pulsar Timing Array. III. Search for gravitational wave signals}",
      journal = {\aap},
         year = 2023,
        month = oct,
       volume = {678},
          eid = {A50},
        pages = {A50},
          doi = {10.1051/0004-6361/202346844},
archivePrefix = {arXiv},
       eprint = {2306.16214},
 primaryClass = {astro-ph.HE},
       adsurl = {https://ui.adsabs.harvard.edu/abs/2023A&A...678A..50E}
}

@ARTICLE{PPTA_GWB,
       author = {{Reardon}, Daniel J. and {Zic}, Andrew and {Shannon}, Ryan M. and {Hobbs}, George B. and {Bailes}, Matthew and {Di Marco}, Valentina and {Kapur}, Agastya and {Rogers}, Axl F. and {Thrane}, Eric and {Askew}, Jacob and {Bhat}, N.~D. Ramesh and {Cameron}, Andrew and {Cury{\l}o}, Ma{\l}gorzata and {Coles}, William A. and {Dai}, Shi and {Goncharov}, Boris and {Kerr}, Matthew and {Kulkarni}, Atharva and {Levin}, Yuri and {Lower}, Marcus E. and {Manchester}, Richard N. and {Mandow}, Rami and {Miles}, Matthew T. and {Nathan}, Rowina S. and {Os{\l}owski}, Stefan and {Russell}, Christopher J. and {Spiewak}, Ren{\'e}e and {Zhang}, Songbo and {Zhu}, Xing-Jiang},
        title = "{Search for an Isotropic Gravitational-wave Background with the Parkes Pulsar Timing Array}",
      journal = {\apjl},
         year = 2023,
        month = jul,
       volume = {951},
       number = {1},
          eid = {L6},
        pages = {L6},
          doi = {10.3847/2041-8213/acdd02},
archivePrefix = {arXiv},
       eprint = {2306.16215},
 primaryClass = {astro-ph.HE},
       adsurl = {https://ui.adsabs.harvard.edu/abs/2023ApJ...951L...6R}
}

@ARTICLE{MPTA_GWB,
       author = {{Grunthal}, Kathrin and {Nathan}, Rowina S. and {Thrane}, Eric and {Champion}, David J. and {Miles}, Matthew T. and {Shannon}, Ryan M. and {Kulkarni}, Atharva D. and {Abbate}, Federico and {Buchner}, Sarah and {Cameron}, Andrew D. and {Geyer}, Marisa and {Gitika}, Pratyasha and {Keith}, Michael J. and {Kramer}, Michael and {Lasky}, Paul D. and {Parthasarathy}, Aditya and {Reardon}, Daniel J. and {Singha}, Jaikhomba and {Venkatraman Krishnan}, Vivek},
        title = "{The MeerKAT Pulsar Timing Array: Maps of the gravitational wave sky with the 4.5-yr data release}",
      journal = {\mnras},
         year = 2025,
        month = jan,
       volume = {536},
       number = {2},
        pages = {1501-1517},
          doi = {10.1093/mnras/stae2573},
archivePrefix = {arXiv},
       eprint = {2412.01214},
 primaryClass = {astro-ph.HE},
       adsurl = {https://ui.adsabs.harvard.edu/abs/2025MNRAS.536.1501G}
}

@ARTICLE{CPTA_GWB,
       author = {{Xu}, Heng and {Chen}, Siyuan and {Guo}, Yanjun and {Jiang}, Jinchen and {Wang}, Bojun and {Xu}, Jiangwei and {Xue}, Zihan and {Caballero}, R. Nicolas and {Yuan}, Jianping and {Xu}, Yonghua and {Wang}, Jingbo and {Hao}, Longfei and {Luo}, Jingtao and {Lee}, Kejia and {Han}, Jinlin and {Jiang}, Peng and {Shen}, Zhiqiang and {Wang}, Min and {Wang}, Na and {Xu}, Renxin and {Wu}, Xiangping and {Manchester}, Richard and {Qian}, Lei and {Guan}, Xin and {Huang}, Menglin and {Sun}, Chun and {Zhu}, Yan},
        title = "{Searching for the Nano-Hertz Stochastic Gravitational Wave Background with the Chinese Pulsar Timing Array Data Release I}",
      journal = {Research in Astronomy and Astrophysics},
         year = 2023,
        month = jul,
       volume = {23},
       number = {7},
          eid = {075024},
        pages = {075024},
          doi = {10.1088/1674-4527/acdfa5},
archivePrefix = {arXiv},
       eprint = {2306.16216},
 primaryClass = {astro-ph.HE},
       adsurl = {https://ui.adsabs.harvard.edu/abs/2023RAA....23g5024X}
}

@article{astro_milestone_pol,
doi = {10.3847/2041-8213/abf2c9},
url = {https://doi.org/10.3847/2041-8213/abf2c9},
year = {2021},
month = {apr},
publisher = {The American Astronomical Society},
volume = {911},
number = {2},
pages = {L34},
author = {Pol, Nihan S. and Taylor, Stephen R. and Zoltan Kelley, Luke and Vigeland, Sarah J. and Simon, Joseph and Chen, Siyuan and Arzoumanian, Zaven and Baker, Paul T. and Bécsy, Bence and Brazier, Adam and Brook, Paul R. and Burke-Spolaor, Sarah and Chatterjee, Shami and Cordes, James M. and Cornish, Neil J. and Crawford, Fronefield and Thankful Cromartie, H. and DeCesar, Megan E. and Demorest, Paul B. and Dolch, Timothy and Ferrara, Elizabeth C. and Fiore, William and Fonseca, Emmanuel and Garver-Daniels, Nathan and Good, Deborah C. and Hazboun, Jeffrey S. and Jennings, Ross J. and Jones, Megan L. and Kaiser, Andrew R. and Kaplan, David L. and Shapiro Key, Joey and Lam, Michael T. and Lazio, T. Joseph W. and Luo, Jing and Lynch, Ryan S. and Madison, Dustin R. and McEwen, Alexander and McLaughlin, Maura A. and Mingarelli, Chiara M. F. and Ng, Cherry and Nice, David J. and Pennucci, Timothy T. and Ransom, Scott M. and Ray, Paul S. and Shapiro-Albert, Brent J. and Siemens, Xavier and Stairs, Ingrid H. and Stinebring, Daniel R. and Swiggum, Joseph K. and Vallisneri, Michele and Wahl, Haley and Witt, Caitlin A. and The NANOGrav Collaboration},
title = {Astrophysics Milestones for Pulsar Timing Array Gravitational-wave Detection},
journal = {The Astrophysical Journal Letters}
}

@article{romano_cornish_review,
author = {Romano, Joseph and Cornish, Neil},
year = {2017},
month = {04},
pages = {},
title = {Detection methods for stochastic gravitational-wave backgrounds: A unified treatment},
volume = {20},
journal = {Living Reviews in Relativity},
doi = {10.1007/s41114-017-0004-1}
}

@software{enterprise,
  author       = {Ellis, Justin A. and
                  Vallisneri, Michele and
                  Taylor, Stephen R. and
                  Baker, Paul T.},
  title        = {ENTERPRISE: Enhanced Numerical Toolbox Enabling a
                   Robust PulsaR Inference SuitE
                  },
  month        = sep,
  year         = 2020,
  publisher    = {Zenodo},
  version      = {v3.0.0},
  doi          = {10.5281/zenodo.4059815},
  url          = {https://doi.org/10.5281/zenodo.4059815},
}

@misc{enterprise_extensions,
  author       = {Stephen R. Taylor and Paul T. Baker and Jeffrey S. Hazboun and Joseph Simon and Sarah J. Vigeland},
  title        = {enterprise\_extensions},
  year         = {2021},
  url          = {https://github.com/nanograv/enterprise_extensions},
  note         = {v2.4.3}
}

@article{HEALpix,
doi = {10.1086/427976},
url = {https://doi.org/10.1086/427976},
year = {2005},
month = {apr},
publisher = {},
volume = {622},
number = {2},
pages = {759},
author = {Górski, K. M. and Hivon, E. and Banday, A. J. and Wandelt, B. D. and Hansen, F. K. and Reinecke, M. and Bartelmann, M.},
title = {HEALPix: A Framework for High-Resolution Discretization and Fast Analysis of Data Distributed on the Sphere},
journal = {The Astrophysical Journal}
}

@article{tbilby,
doi = {10.3847/1538-4365/ad9deb},
url = {https://doi.org/10.3847/1538-4365/ad9deb},
year = {2025},
month = {jan},
publisher = {The American Astronomical Society},
volume = {276},
number = {2},
pages = {50},
author = {Tong, Hui and Guttman, Nir and Clarke, Teagan A. and Lasky, Paul D. and Thrane, Eric and Payne, Ethan and Nathan, Rowina and Farr, Ben and Fishbach, Maya and Ashton, Gregory and Marco, Valentina Di},
title = {Transdimensional Inference for Gravitational-wave Astronomy with Bilby},
journal = {The Astrophysical Journal Supplement Series}
}

@software{ptmcmc,
       author = {{Ellis}, Justin and {van Haasteren}, Rutger},
        title = "{PTMCMCSampler: Parallel tempering MCMC sampler package written in Python}",
 howpublished = {Astrophysics Source Code Library, record ascl:1912.017},
         year = 2019,
        month = dec,
          eid = {ascl:1912.017},
archivePrefix = {ascl},
       eprint = {1912.017},
       adsurl = {https://ui.adsabs.harvard.edu/abs/2019ascl.soft12017E}
}

@article{dynesty,
    author = {Speagle, Joshua S},
    title = {dynesty: a dynamic nested sampling package for estimating Bayesian posteriors and evidences},
    journal = {Monthly Notices of the Royal Astronomical Society},
    volume = {493},
    number = {3},
    pages = {3132-3158},
    year = {2020},
    month = {02},
    issn = {0035-8711},
    doi = {10.1093/mnras/staa278},
    url = {https://doi.org/10.1093/mnras/staa278},
    eprint = {https://academic.oup.com/mnras/article-pdf/493/3/3132/32890730/staa278.pdf},
}

@article{bilby,
    author = "Ashton, Gregory and others",
    title = "{BILBY: A user-friendly Bayesian inference library for gravitational-wave astronomy}",
    eprint = "1811.02042",
    archivePrefix = "arXiv",
    primaryClass = "astro-ph.IM",
    doi = "10.3847/1538-4365/ab06fc",
    journal = "Astrophys. J. Suppl.",
    volume = "241",
    number = "2",
    pages = "27",
    year = "2019"
}

@software{bilby_doi,
    author       = {Colm Talbot and
                    Gregory Ashton and
                    Moritz Hübner and
                    Matt Pitkin and
                    plasky and
                    Michael J. Williams and
                    asb5468 and
                    Aditya Vijaykumar and
                    Rory Smith and
                    SMorisaki and
                    John Veitch and
                    Nikhil Sarin and
                    Duncan Macleod and
                    Daniel Williams and
                    JasperMartins and
                    MarcArene and
                    C P L Berry and
                    Vivien Raymond and
                    Ceciliogq and
                    Ivan Markin and
                    David Keitel and
                    AlexandreGoettel and
                    Lorenzo Pompili and
                    Mick Wright and
                    oliviawilk and
                    noahewolfe and
                    jacobgolomb and
                    Shichao Wu and
                    Rhiannon Udall and
                    Michael Pürrer},
    title        = {bilby-dev/bilby: v.2.7.1},
    month        = nov,
    year         = 2025,
    publisher    = {Zenodo},
    version      = {v2.7.1},
    doi          = {10.5281/zenodo.17533961},
    url          = {https://doi.org/10.5281/zenodo.17533961},
    swhid        = {swh:1:dir:3840032346ac7f56582e6c74cc48dccc33747418
                    ;origin=https://doi.org/10.5281/zenodo.14025463;vi
                    sit=swh:1:snp:b4b0318c71303094707fd61e3305dd2addf1
                    a743;anchor=swh:1:rel:7b67a76d1e7e224899d337492665
                    5fa8e0e7074c;path=bilby-dev-bilby-710e180
                    },
    }

@article{prod_space_samp_1995,
 ISSN = {00359246},
 URL = {http://www.jstor.org/stable/2346151},
 author = {Bradley P. Carlin and Siddhartha Chib},
 journal = {Journal of the Royal Statistical Society. Series B (Methodological)},
 number = {3},
 pages = {473--484},
 publisher = {[Royal Statistical Society, Oxford University Press]},
 title = {Bayesian Model Choice via Markov Chain Monte Carlo Methods},
 urldate = {2026-03-18},
 volume = {57},
 year = {1995}
}

@article{prod_space_samp_2001,
author = {Simon J Godsill},
title = {On the Relationship Between Markov chain Monte Carlo Methods for Model Uncertainty},
journal = {Journal of Computational and Graphical Statistics},
volume = {10},
number = {2},
pages = {230--248},
year = {2001},
publisher = {Taylor \& Francis},
doi = {10.1198/10618600152627924},
URL = {https://doi.org/10.1198/10618600152627924},
eprint = {https://doi.org/10.1198/10618600152627924}
}

@article{prod_space_samp_2015,
   title={Bayesian model selection without evidences: application to the dark energy equation-of-state},
   volume={455},
   ISSN={1365-2966},
   url={http://dx.doi.org/10.1093/mnras/stv2217},
   DOI={10.1093/mnras/stv2217},
   number={3},
   journal={Monthly Notices of the Royal Astronomical Society},
   publisher={Oxford University Press (OUP)},
   author={Hee, S. and Handley, W. J. and Hobson, M. P. and Lasenby, A. N.},
   year={2015},
   month=nov, pages={2461–2473} }

@ARTICLE{HD,
       author = {{Hellings}, R.~W. and {Downs}, G.~S.},
        title = "{Upper limits on the isotropic gravitational radiation background from pulsar timing analysis.}",
      journal = {\apjl},
         year = 1983,
        month = feb,
       volume = {265},
        pages = {L39-L42},
          doi = {10.1086/183954},
       adsurl = {https://ui.adsabs.harvard.edu/abs/1983ApJ...265L..39H}
}

@article{anis_cosmo_psd,
doi = {10.3847/1538-4357/ac86cc},
url = {https://doi.org/10.3847/1538-4357/ac86cc},
year = {2022},
month = {oct},
publisher = {The American Astronomical Society},
volume = {938},
number = {2},
pages = {115},
author = {Kaiser, Andrew R. and Pol, Nihan S. and McLaughlin, Maura A. and Chen, Siyuan and Hazboun, Jeffrey S. and Kelley, Luke Zoltan and Simon, Joseph and Taylor, Stephen R. and Vigeland, Sarah J. and Witt, Caitlin A.},
title = {Disentangling Multiple Stochastic Gravitational Wave Background Sources in PTA Data Sets},
journal = {The Astrophysical Journal}
}

@article{pair_cov_romano,
  title = {Common-spectrum process versus cross-correlation for gravitational-wave searches using pulsar timing arrays},
  author = {Romano, Joseph D. and Hazboun, Jeffrey S. and Siemens, Xavier and Archibald, Anne M.},
  journal = {Phys. Rev. D},
  volume = {103},
  issue = {6},
  pages = {063027},
  numpages = {8},
  year = {2021},
  month = {Mar},
  publisher = {American Physical Society},
  doi = {10.1103/PhysRevD.103.063027},
  url = {https://link.aps.org/doi/10.1103/PhysRevD.103.063027}
}

@article{ng15_gwb_methods,
  title = {NANOGrav 15-year gravitational-wave background methods},
  author = {Johnson, Aaron D. and Meyers, Patrick M. and Baker, Paul T. and Cornish, Neil J. and Hazboun, Jeffrey S. and Littenberg, Tyson B. and Romano, Joseph D. and Taylor, Stephen R. and Vallisneri, Michele and Vigeland, Sarah J. and Olum, Ken D. and Siemens, Xavier and Ellis, Justin A. and van Haasteren, Rutger and Hourihane, Sophie and Agazie, Gabriella and Anumarlapudi, Akash and Archibald, Anne M. and Arzoumanian, Zaven and Blecha, Laura and Brazier, Adam and Brook, Paul R. and Burke-Spolaor, Sarah and B\'ecsy, Bence and Casey-Clyde, J. Andrew and Charisi, Maria and Chatterjee, Shami and Chatziioannou, Katerina and Cohen, Tyler and Cordes, James M. and Crawford, Fronefield and Cromartie, H. Thankful and Crowter, Kathryn and DeCesar, Megan E. and Demorest, Paul B. and Dolch, Timothy and Drachler, Brendan and Ferrara, Elizabeth C. and Fiore, William and Fonseca, Emmanuel and Freedman, Gabriel E. and Garver-Daniels, Nate and Gentile, Peter A. and Glaser, Joseph and Good, Deborah C. and G\"ultekin, Kayhan and Jennings, Ross J. and Jones, Megan L. and Kaiser, Andrew R. and Kaplan, David L. and Kelley, Luke Zoltan and Kerr, Matthew and Key, Joey S. and Laal, Nima and Lam, Michael T. and Lamb, William G. and Lazio, T. Joseph W. and Lewandowska, Natalia and Liu, Tingting and Lorimer, Duncan R. and Luo, Jing and Lynch, Ryan S. and Ma, Chung-Pei and Madison, Dustin R. and McEwen, Alexander and McKee, James W. and McLaughlin, Maura A. and McMann, Natasha and Meyers, Bradley W. and Mingarelli, Chiara M. F. and Mitridate, Andrea and Ng, Cherry and Nice, David J. and Ocker, Stella Koch and Pennucci, Timothy T. and Perera, Benetge B. P. and Pol, Nihan S. and Radovan, Henri A. and Ransom, Scott M. and Ray, Paul S. and Sardesai, Shashwat C. and Schmiedekamp, Carl and Schmiedekamp, Ann and Schmitz, Kai and Shapiro-Albert, Brent J. and Simon, Joseph and Siwek, Magdalena S. and Stairs, Ingrid H. and Stinebring, Daniel R. and Stovall, Kevin and Susobhanan, Abhimanyu and Swiggum, Joseph K. and Turner, Jacob E. and Unal, Caner and Wahl, Haley M. and Witt, Caitlin A. and Young, Olivia},
  collaboration = {NANOGrav Collaboration},
  journal = {Phys. Rev. D},
  volume = {109},
  issue = {10},
  pages = {103012},
  numpages = {29},
  year = {2024},
  month = {May},
  publisher = {American Physical Society},
  doi = {10.1103/PhysRevD.109.103012},
  url = {https://link.aps.org/doi/10.1103/PhysRevD.109.103012}
}

@article{cosmo_back,
doi = {10.1088/1361-6382/aac608},
url = {https://doi.org/10.1088/1361-6382/aac608},
year = {2018},
month = {jul},
publisher = {IOP Publishing},
volume = {35},
number = {16},
pages = {163001},
author = {Caprini, Chiara and Figueroa, Daniel G},
title = {Cosmological backgrounds of gravitational waves},
journal = {Classical and Quantum Gravity}
}

@article{metropolis,
    author = {Metropolis, Nicholas and Rosenbluth, Arianna W. and Rosenbluth, Marshall N. and Teller, Augusta H. and Teller, Edward},
    title = {Equation of State Calculations by Fast Computing Machines},
    journal = {The Journal of Chemical Physics},
    volume = {21},
    number = {6},
    pages = {1087-1092},
    year = {1953},
    month = {06},
    issn = {0021-9606},
    doi = {10.1063/1.1699114},
    url = {https://doi.org/10.1063/1.1699114},
    eprint = {https://pubs.aip.org/aip/jcp/article-pdf/21/6/1087/18802390/1087_1_online.pdf},
}

@article{hasting,
    author = {Hastings, W. K.},
    title = {Monte Carlo sampling methods using Markov chains and their applications},
    journal = {Biometrika},
    volume = {57},
    number = {1},
    pages = {97-109},
    year = {1970},
    month = {04},
    issn = {0006-3444},
    doi = {10.1093/biomet/57.1.97},
    url = {https://doi.org/10.1093/biomet/57.1.97},
    eprint = {https://academic.oup.com/biomet/article-pdf/57/1/97/23940249/57-1-97.pdf},
}

@book{order_stat,
  title={Order Statistics},
  author={David, H.A. and Nagaraja, H.N.},
  isbn={9780471654018},
  series={Wiley Series in Probability and Statistics},
  url={https://books.google.com/books?id=bdhzFXg6xFkC},
  year={2004},
  publisher={Wiley}
}
\bibliographystyle{aasjournalv7}

\end{document}